\documentclass[11pt]{article}

\usepackage{graphicx,amsthm,amsmath,amssymb,hyperref,xcolor}		
\usepackage{fullpage}
\usepackage{thmtools}

\usepackage{booktabs}

\usepackage{tabularray}
 \usepackage{tikz}
\usetikzlibrary{
    arrows,
    tikzmark,
    calc
}
\newtheorem{lemma}{Lemma}
\newtheorem{corollary}{Corollary}
\newtheorem{proposition}{Proposition} 
\newtheorem{theorem}{Theorem}

\theoremstyle{definition}
\newtheorem{definition}{Definition}
\newtheorem{example}{Example}

\usepackage[framemethod=tikz]{mdframed}
\surroundwithmdframed[linecolor=gray,linewidth=2pt,leftline=true,topline=false,bottomline=false,rightline=false,fontcolor=gray]{highlight}

\usepackage{array,multirow} 
\usepackage{enumitem}

\usepackage{xspace}

\usepackage{cleveref}

\newcommand{\DL}{\mathcal{D}}

\newcommand{\Dom}{\mathrm{Dom}}

\newcommand{\dom}{\operatorname{dom}}

\newcommand{\FO}{\mathrm{FO}}

\newcommand{\LOGSPACE}{{\mathsf L}}
\newcommand{\NLOGSPACE}{\mathsf {NL}}
\newcommand{\MC}{\mathsf {MC}}

\colorlet{structure}{blue}
\newcommand{\dep}{\mathrm{dep}}
\newcommand{\adep}{\mathrm{adep}}

\newcommand{\bl}{\mathrm{Block}}

\newcommand{\commentout}[1]{{}}

\newcommand{\tu}[1]{\overline{#1}}

\usepackage[most]{tcolorbox}
\newtcolorbox{mytodo}[2][]{
  arc=5mm,
  lower separated=false,
  enhanced,
  breakable,
  title={#2}, % Set the title explicitly
  #1 % Allow additional optional parameters
}

\makeatletter
\newcommand{\my@notimpliesaux}[2]{%
  \ooalign{$#1\rightarrow$\cr
           \hidewidth$#1/\mkern-3mu/$\hidewidth\cr}}
\DeclareRobustCommand{\mynotimplies}{\mathrel{\mathpalette\my@notimpliesaux\relax}}
\makeatother

\newcommand{\Ptime}{{\rm PTIME}}

\newcommand{\NL}{{\rm NL}}
\newcommand{\logspace}{{\rm LOGSPACE}}

\begin{document}

\title{On Block Disjunctions of Dependence Atoms\footnote{{\bf AI Statement:} No AI tools were used in the  research reported here or in the writing of this paper.}}

\author{Arnaud Durand\\
Université Paris Cité, Paris, France \\
arnaud.durand@u-pariscite.fr  \and
Phokion G. Kolaitis\\
University of California Santa Cruz, USA\\
kolaitis@ucsc.edu
  }

\maketitle

\begin{abstract}
Dependence logic is a formalism for reasoning about  notions of dependence and independence encountered in different areas of science. The building blocks of dependence logic are functional dependencies, which, in the context of dependence logic, are called dependence atoms. Disjunctions of dependence atoms are one of the syntactically simplest fragments of dependence logic. Their semantics involve a horizontal decomposition of a relation into parts, so that each disjunct of the disjunction at hand is satisfied by one of these parts. Thus, disjunctions of  dependence atoms constitute a relaxation of functional dependencies
that may hold in a database while each of the associated functional dependencies in the disjunction fails.
 Block disjunctions are a stricter, yet a   more natural and sensible such relaxation, 
where in a block disjunction there is a variable such that  all tuples agreeing on that variable must be put into the same parts of the horizontal decomposition.
Here, we investigate the model-checking problem for block disjunctions of two dependence atoms. 
We establish that the model-checking problem for block disjunctions of two dependence atoms exhibits a trichotomy,  namely, it is $\NLOGSPACE$-complete or $\LOGSPACE$-complete or first-order definable.

%The boundary of the trichotomy for block disjunctions of two dependence atoms, however, is substantially different from that of 
%ordinary disjunctions. In particular,
%the model-checking problem can be first-order definable  for block disjunctions whose unblocked version is $\NLOGSPACE$-complete; furthermore, it can be $\LOGSPACE$-complete or even $\NLOGSPACE$-complete for block disjunctions whose unblocked version is 
%first-order definable.

\end{abstract}


%%%%%%%%%%%%%%%%%%%%%%%%%%%%%%%%%%%%%%%
%%%%%%%%%%%%%%%%%%%%%%%%%%%%%%%%%%%%%%%
\section{Introduction}
Functional dependencies are the most fundamental and extensively studied integrity constraints on relational databases.  They were introduced by Codd \cite{DBLP:persons/Codd71a} and then studied by Armstrong \cite{DBLP:conf/ifip/Armstrong74}, Beeri and Bernstein \cite{DBLP:journals/tods/BeeriB79}, and other researchers in the early days of the relational data model.  Functional dependencies are the essential building blocks of dependence logic $\DL$, which was introduced by V\"a\"an\"anen in 2007 \cite{Vaananen-book} with the aim  to develop a formalism for reasoning about notions of dependence and independence that are encountered across different areas of science, from relational databases and probability theory to quantum mechanics and social choice theory.  
 
 Dependence logic $\DL$ augments the syntax of first-order logic $\FO$ with \emph{dependence atoms}, where a dependence atom
 is an expression of the form
$\dep(x_1,\ldots,x_n,y)$ denoting the functional dependency  $x_1  \ldots x_n \rightarrow y$. 
 Even though the syntax of $\DL$ has a first-order flavor, its semantics is inherently second-order, as already evidenced by the semantics of disjunction in $\DL$.  As a concrete example, consider a disjunction $\dep(\overline{x},y) \vee \dep(\overline{z},w)$ of two dependence atoms. According to  the semantics of dependence logic, a relation $R$ satisfies $\dep(\overline{x},y) \vee \dep(\overline{z},w)$ if and only if there are two relations $R_1$ and $R_2$ with   $R = R_1\cup R_2$ and such that $R_1$ satisfies
 $\dep(\overline{x},y)$ and
 $R_2$ satisfies $\dep(\overline{z},w)$.
  In the recent paper \cite{FKM-CSL-2026}, it was argued  that
  disjunctions of two dependence atoms constitute a collection of natural integrity constraints that are worthy of investigation from a database-theoretic perspective.   
   % that are substantially different from the
   %extensively studied equality-generated dependences and tuple-generating dependencies. 
Disjunctions of dependence atoms express constraints that   relax  functional dependencies;  as such,  they are more likely to hold than the underlying functional dependencies, and are tailored to model a state of affairs in which  two functional dependencies may fail on a relation, but they hold on complementary parts of that relation.
%\item  It is often the case that certain functional dependencies do not hold on the databases of interest. In \cite{FKM-CSL-2026}, it was argued that disjunctions of two dependence atoms constitute a collection of integrity constraints that are more relaxed than functional dependencies (hence, more likely to hold). At the same time, disjunctions of two dependence atoms possess tame algorithmic behavior, because their model-checking problem is in $\NLOGSPACE$ or lower. 
To illustrate this feature, consider the relational schema $R(\texttt{instructor}, \texttt{course}, \texttt{department})$ and let $T$ be the following database relation:

 \begin{center}
        \begin{tabular}{ccc}\toprule
         \tikzmarknode{var1}{\texttt{instructor}} & \texttt{course} & \tikzmarknode{var2}{\texttt{department}} \\\midrule
            \texttt{Vianu} & \texttt{DB180} & \tikzmarknode{ass3}{\texttt{Computer Science}} \\
            \tikzmarknode{ass1}{\texttt{Aho}} & \texttt{Alg101} & \tikzmarknode{ass2}{\texttt{Computer Science}}\ \\
            \texttt{Aho} & \texttt{Alg201} & \texttt{Computer Science} \\
            \texttt{Lee} & \texttt{Calc3} & \texttt{Mathematics} \\
            \texttt{Jones} & \texttt{Calc3} & \texttt{Economics} \\
            \bottomrule
        \end{tabular}
    \end{center}

  Clearly, we have that 
         $T  \not \models (\texttt{instructor} \rightarrow \texttt{course})$
       and  $T\not \models (\texttt{course} \rightarrow \texttt{department})$.  However, 
we claim that
     $T\models (\texttt{instructor} \rightarrow \texttt{course}) \vee (\texttt{course} \rightarrow \texttt{department})$.
Indeed,
     the relation $T$ can be decomposed into a {\color{blue}{blue}} sub-relation  $T_1$ and a {\color{teal}{teal}} sub-relation $T_2$, as shown below:
    %\smallskip

    \begin{center}
        \begin{tabular}{ccc}\toprule
         \tikzmarknode{var1}{\texttt{instructor}} & \texttt{course} & \tikzmarknode{var2}{\texttt{department}} \\\midrule
            \texttt{\color{blue}{Vianu}} & \texttt{\color{blue}{DB180}} & \tikzmarknode{ass3}{\texttt{\color{blue}{Computer Science}}} \\
            \tikzmarknode{ass1}{\texttt{\color{teal}{Aho}}} & \texttt{\color{teal}{Alg101}} & \tikzmarknode{ass2}{\texttt{\color{teal}{Computer Science}}}\ \\
            \texttt{\color{teal}{Aho}} & \texttt{\color{teal}{Alg201}} & \texttt{\color{teal}{Computer Science}} \\
            \texttt{\color{blue}{Lee}} & \texttt{\color{blue}{Calc3}} & \texttt{\color{blue}{Mathematics}} \\
            \texttt{\color{teal}{Jones}} & \texttt{\color{teal}{Calc3}} & \texttt{\color{teal}{Economics}} \\
            \bottomrule
        \end{tabular}
    \end{center}
    
We now have that $T_1\models {(\texttt{instructor} \rightarrow \texttt{course})}$ 
        and 
        $T_2\models (\texttt{course} \rightarrow \texttt{department})$.  
Therefore,  we also have  $T\models{(\texttt{instructor} \rightarrow \texttt{course})} \vee (\texttt{course} \rightarrow \texttt{department})$.

  Observe that in this example the  sub-relations $T_1$ and $T_2$ have another desirable property, namely, each of them is
  an $\texttt{instructor}$-block. This means that if an assignment $s$ in $T$ is in the sub-relation $T_i$, $i=1,2$, then every assignment $s'$ in $T$ such that $s(\texttt{instructor})=s'(\texttt{instructor})$ is also 
 in $T_i$. In this case, we say that the team $T$ satisfies the \emph{block disjunction}
 
 \centerline{$T\models (\texttt{instructor} \rightarrow \texttt{course})  \vee^b_{\texttt{instructor}} (\texttt{course} \rightarrow \texttt{department}).$}
 
 %Note, however, that  $T\not \models (\texttt{instructor} \rightarrow \texttt{course})  \vee^b_{\texttt{course}} (\texttt{course} \rightarrow \texttt{department})$, since the two assignments with value $\texttt{Cal3}$ for the course are
Block disjunctions are stricter than standard ``unblocked'' disjunctions in dependence logic. As integrity constraints, they are superior to ordinary disjunctions in dependence logic because they do not allow blocks to be split  (e.g., splitting an $\texttt{instructor}$-block  could be a ``cheap'' way to satisfy $(\texttt{instructor} \rightarrow \texttt{course}) \vee (\texttt{course} \rightarrow \texttt{department}$)). Thus, block disjunctions relax functional dependencies in a more  controlled and sensible way than ``unblocked'' disjunctions  do.
Disallowing blocks to split was of the essence in the work
on horizontal decompositions by De Bra and Paredaens \cite{DBLP:journals/ipl/BraP83} (see also \cite{DeBraThesis87} and \cite[Chapter 5]{DBLP:books/sp/ParedaensBGG89}).  The  idea was to decompose a relation $T$ into two sub-relations $T_1$ and $T_2$, so that $T_1$ is the largest part of $T$ that satisfies a functional dependency $x\rightarrow y$ and respects the block condition on $x$, while $T_2$ satisfies the \emph{anti-functional} dependency $x \mynotimplies y$, i.e., 
for every tuple  in $T_2$, there is at least one other tuple that agrees on $x$ but disagrees on $y$.

 %Discuss \emph{horizontal decompositions} in \cite{}, as an early version of a block disjunction with a functional dependency and an afunctional dependency as its disjuncts. The motivation was to identify the largest  part of a relation that satisfies a functional dependency $X \rightarrow Y$ and respects the block condition on $X$ while in the remaining part any two tuples that agree on $X$ disagree on $Y$ hence strongly violates the functional dependency. 

 It should be noted that the ability of a class of dependencies to express  interesting integrity constraints on databases is only one important desideratum. An equally important and also pragmatic desideratum is the tractability of the model-checking problem for the class of dependencies at hand.
 
With these considerations in mind, we investigate here the complexity of  the model-checking problem for block disjunctions of two dependence atoms
and obtain a complete classification.

 In the case of standard ``unblocked'' disjunctions of two dependence atoms, a complexity-theoretic trichotomy was established  in~\cite{FKM-CSL-2026}:
 for every disjunction of two dependence atoms, the model-checking problem is  $\NL$-complete or it  $\logspace$-complete or it is first-order definable, where
 $\NL$ is the class of all decision problems solvable in non-deterministic logarithmic space and $\LOGSPACE$ is the class of all decision problems solvable in deterministic logarithmic space.
Our main result asserts that the model-checking problem for block disjunctions of two dependence atoms exhibits a trichotomy along the lines of $\NLOGSPACE$-completeness, $\LOGSPACE$-completeness, and first-order rewritability as well. However, the boundary of the trichotomy for block disjunctions of two dependence atoms is substantially different from that of standard disjunctions. Concretely,
the model-checking problem can be first-order definable  for block disjunctions whose unblocked version is $\NLOGSPACE$-complete; it can be $\LOGSPACE$-complete for block disjunctions whose unblocked version is 
first-order definable; finally, it can be $\NLOGSPACE$-complete  for block disjunctions whose unblocked version is 
first-order definable.

As an illustration, consider again the relational schema $R(\texttt{instructor}, \texttt{course}, \texttt{department})$. Our classification result implies that the following statements are true:
\begin{itemize}
\item The model-checking problem for the block disjunction

\centerline{
$(\texttt{instructor} \rightarrow \texttt{course}) \vee^b_{\texttt{instructor}}(\texttt{course} \rightarrow \texttt{department})$} is first-order definable (while for the ``unblocked'' version, it is $\NLOGSPACE$-complete \cite{FKM-CSL-2026}).
\item 
The model-checking problem for the block disjunction

\centerline{
$(\texttt{instructor} \rightarrow \texttt{course}) \vee^b_{\texttt{course}}(\texttt{instructor} \rightarrow \texttt{course})$} is $\LOGSPACE$-complete (while for the ``unblocked'' version, it is first-order definable \cite{FKM-CSL-2026}).

\item 
The model-checking problem for the block disjunction

\centerline{
$(\texttt{instructor} \rightarrow \texttt{course}) \vee^b_{\texttt{course}}(\texttt{instructor} \rightarrow \texttt{department})$} is $\NLOGSPACE$-complete (while for the ``unblocked'' version, it is first-order definable \cite{FKM-CSL-2026}).
\end{itemize}

As regards the method used to prove the classification theorem, 
several approaches exist for tackling the complexity of the model-checking problem under team semantics. For example,~\cite{DurandKV24} proposed a systematic way for this based on compilation to the satisfiability problem and its variants. However, in order to establish a comprehensive classification of complexity, one must be able to handle the many syntactic subtleties of a formula and, consequently, one must develop techniques that are precise enough to highlight the differences between similar fragments. 
%It is also important that the techniques be transparent and reusable and, for that, that they allow  for uniform proofs. 
In the present paper, the main tool for establishing $\NLOGSPACE$-hardness   is the introduction and systematic use of the graph of forbidden patterns of a relation with respect to  a block disjunction of two dependence atoms. This graph describes the incompatibilities between blocks with respect to the functional dependences in the disjunction.
It is a stepping stone in reducing  {\sc 2-SAT} to the model-checking problem for block disjunctions of two dependence atoms: based on the shape of the forbidden graphs, teams can then be instantiated in each considered subcase to express the {\sc 2-SAT} problem.

The rest of the paper is structured as follows. Section 2 contains a minimum amount of the necessary background material about dependence logic. Section 3 contains the proof of the complexity classification: the first-order cases are treated in Section 3.1, while an analysis that identifies the remaining nine cases is given in Section 3.2; the notion of the graph of forbidden patterns is introduced in Section 3.3 and then used extensively in Section 3.4 to give a uniform proof of the nine cases.  Section 4 contains a brief discussion of anti-functional dependencies and related complexity results. Finally, Section 5 contains a discussion of directions for future research.

\section{Preliminaries}~\label{sec:preliminaries}

We assume familiarity with  the complexity classes $\LOGSPACE$ and $\NLOGSPACE$ of all decisions problems solvable in deterministic (respectively, non-deterministic) logarithmic space, as well as familiarity with first-order many-one reductions and logarithmic-space many-one reductions between decision problems. In what follows $\FO$ denotes first-order logic with its standard semantics. 

Dependence logic $\DL$ augments the syntax of $\FO$ with dependence atoms $\dep(\tu x,y)$, where
$\tu x =(x_1,\ldots,x_k)$ is a (possibly empty) tuple of variables and $y$ is a variable; thus, the syntax of $\DL$ is given by the context-free grammar
$\varphi:= 
(x_i=x_j) \ |\  R(\tu x) \ |\ \dep(\tu x,y) \ |\ \varphi\vee\varphi \ |\ \varphi\wedge \varphi\  |\
\exists x_i \varphi \ |\  \forall x_i \varphi.
$ The definition of the semantics for the entire $\DL$ can be found in \cite{Vaananen-book} (see also \cite{hodges97,hodges07}).
 Here, we give the semantics for disjunctions of dependence atoms, i.e.,  
for the fragment of $\DL$ given by the context-free grammar $\varphi:= \dep(\tu x,y) \ |\ \varphi\vee\varphi$. 
Since a dependence atom is a functional dependency on a relation, the semantics  involve sets of assignments, called \emph{teams}, instead of single assignments.

\begin{definition}
Let $A$ be a set, and $V=\{x_1,\ldots,x_k\}$ be a finite (possibly empty) set  of
variables. A  \emph{team} on $A$ with domain $\Dom(X) = V$ is a finite set $X$ of assignments $s\colon V\rightarrow A$.
\end{definition}

%phk I do not understand the next sentence
%If $\tu x=( x_1,\ldots,x_n)$, where  $x_i\in V$, then  $X(\tu x):=\{s(\tu x) : s \in X\}$ denotes the $n$-ary relation of $A$, where $s(\tu x):=( s(x_1),\ldots,s(x_n))$. Let $\tu x$, $\tu y$ be tuples of variables and $v$ be any variable. Below and in the rest of this paper, we will consider  formulas  defined by the following grammar :

%\[\varphi:= \varphi\vee\varphi \ |\ \dep(\tu x,y) %\ |\  \adep(\tu x,\tu y),
%\]

%The semantics is defined as follows.

%\begin{definition}\label{defin:semantic}
%Let $A$ be a set, let $X$ be a team of $A$, and let $\varphi$ be a disjunction of dependence atoms whose set of variables is included in $\Dom(X)$. %Then $\mA \models_X \varphi$, if 
%\begin{itemize}
%\item  $\dep(\tu x, v)$ is a \emph{dependence atom}, with the semantic rule
%\begin{description}
%\item $X \models \dep(\tu x, v)$ iff for all $s, %s' \in X$, if $s(\tu x)=s'(\tu x)$, then %$s(v)=s'(v)$;
%\end{description}
%\item  $\adep(\tu x,\tu y)$ %and $\tu x \mid \tu %y$ are 
%is an \emph{anonymity atom}, with the semantic rule %and \emph{exclusion} atoms, respectively, with the semantic rules
%\begin{description}
%\item $X \models \tu x\ \Upsilon\ \tu y$ iff for all $s\in X$ there exists an $s' \in X$ such that $s'(\tu x)=s(\tu x)$ and
%$s'(\tu y)\ne s(\tu y)$. 
%\end{description}
%\item the semantic of disjunction is given by:
%\begin{description}
%    \item[]  $X \models \psi \vee \theta$ iff  there are $Y$ and $Z$ such that $Y \cup Z=X$,  $Y \models \psi$ and $Z \models \theta$. 
%\end{description}
%\end{itemize}

\begin{definition}\label{defin:semantic}
Let $A$ be a set, let $X$ be a team on $A$, and consider  disjunctions of dependence atoms whose set of variables is included in $\Dom(X)$. We distinguish the following cases:
%Then $\mA \models_X \varphi$, if 
\begin{itemize}
\item $X \models \dep(\tu x, y)$ if for all $s, s' \in X$ such that $s(\tu x)=s'(\tu x)$, we have that $s(y)=s'(y)$;
    \item  $X \models \varphi \vee \psi$ if  there are two teams $Y$ and $Z$  with  $X= Y \cup Z$ and such that   $Y \models \varphi$ and $Z \models \psi$. 
\end{itemize}
\end{definition}
If $\tu x$ is an empty tuple of variables, then we write $\dep(y)$, instead of $\dep(\tu x, y)$, and refer to $\dep(y)$ as a 
\emph{constancy} atom.  Clearly, $X \models \dep(y)$ if all assignments $s$ in $X$ take the same value on $y$.

The preceding semantics is called the \emph{lax semantics}. In the \emph{strict semantics}, the rule for the semantics of  disjunction is modified by adding the requirement $Y\cap Z = \emptyset$. For disjunctions of dependence atoms, there is no difference between lax semantics and strict semantics.

\subsubsection*{Block disjunction. }
As we just saw, in team semantics, disjunction splits a team into two subteams each satisfying separate properties. There are situations, however, in which the splitting needs to also take into account the values of a given variable or a set of variables. This is the case for example in databases where inconsistent data needs to be repaired by splitting rows between the ones that satisfy a given dependence constraint on a set of attributes and those that do not satisfy it. In view of this, we consider  the notion of a block disjunction $ \varphi \vee^b_x \psi$, introduced in~\cite{DurandKV24}.

\begin{definition}[Block] Let $X$ be a team. A subteam  $Y\subseteq X$ is an 
$x$-\emph{block} of $X$ if for all $s,s'\in X$, the following holds: if $s\in Y$ and $s(x)=s'(x)$, then $s'\in Y$.
%\[
%s\in Y \wedge s(x)=s'(x) \longrightarrow  s'\in Y.
%\]
\end{definition}

\begin{definition}[Block Disjunction]\label{def:blockdis}
Let $\varphi \vee^b_x \psi$ be a block disjunction and let $X$ be a team with $x\in Dom(X)$.
\begin{itemize}
\item  We say that 
$X \models \varphi \vee^b_x \psi$ if 
there are two teams $Y, Z$ with $X =Y\cup Z$ such that  $Y \models \varphi$ ,  $Z\models \psi$,
   and  $Y$ and $Z$ are $x$-blocks.
   
\item  We say that $X$ \emph{satisfies the  strict block disjunction $\varphi \vee^b_x \psi$}, denoted
$X \models \varphi \vee^b_x \psi$, if $X \models \varphi \vee_x \psi$ and, in addition, 
we have that        $Y(x) \cap Z(x) = \emptyset$.
\end{itemize}
\end{definition}

A strict block disjunction is a more stringent constraint than the one imposed by the  strict semantics of disjunction. Indeed,  the condition $Y(x) \cap Z(x) = \emptyset$  implies $Y\cap Z=\emptyset$, but the converse is not true, in general. Interestingly, the strict block disjunction is similar to the separating conjunction of separation logic (see, e.g.,  \cite{HAASE2021103063}).

\section{Complexity classification of the block disjunction of two dependence atoms}~\label{sec:complexity classification}

Let $\varphi$ be a block disjunction of the form $\dep(x_1,\ldots,x_m,y) \vee^b_{t} \dep(z_1,\ldots,z_n, w)$, where $m,n\geq 1$ and $t$ is one of the variables occurring in this disjunction.  
We will often write $\overline{x}$ to denote $x_1,\ldots,x_m$
and $\overline{z}$ to denote $z_1,\ldots,z_n$, respectively. Note that we do not consider  trivial  dependence atoms, that is, dependence atoms $\dep(x_1,...,x_m,y)$ such that $y\in\{x_1,..,x_n\}$; the reason is that  every team satisfies these atoms. 
Note  also that, in a block disjunction  $\dep(x_1,\ldots,x_m,y) \vee^b_{t} \dep(z_1,\ldots,z_n, w)$, some of the $x_i$'s may coincide with some of the $z_j$'s. Furthermore, $y$ and $w$ may or may not be equal to each other, while $y$ may be one of the $z_j$ and $w$ may be one of the $x_i$'s. 
%\textcolor{blue}{In such a block disjunction, variables $y$ and $w$ are said to have a \emph{dependent} occurrence}.\phokion{I am not sure that the notion of dependent occurrence is needed.} 
In what follows, we will say that a variable $v$ has an \emph{independent occurrence} in $\dep(x_1,\ldots,x_m,y) \vee^b_{t} \dep(z_1,\ldots,z_n, w)$ if $v$ is one of the $x_i$'s or  one of the $z_j$'s. Clearly,
not every occurrence of $v$ need be an independent one.

The next lemma, whose proof is straightforward, establishes a  general $\NL$-upper-bound for the model-checking problem of block disjunctions.

\begin{lemma}
    Let $\varphi=\dep(x_1,\ldots,x_m,y) \vee^b_{t} \dep(z_1,\ldots,z_n, w)$, where $m,n\geq 1$. Then $\MC(\varphi)\in \NL$
\end{lemma}

\begin{proof}
  Let  $\varphi$ be the formula $\dep(\overline{x},y)\vee_t^b \dep(\overline{z},w)$.
We will show that testing whether a team $X$ satisfies $\varphi$ has a logarithmic-space reduction to $2$-SAT, hence $\MC(\varphi)$ is in $\NLOGSPACE$. Towards this, for every assignment $s\in X$,  introduce two propositional variables $Y[s]$ and $ Z[s]$. Let $\Psi_X$ be the following $2$-CNF formula:

\begin{align*}
\Psi_X = & \bigwedge_{s\in X} Y[s] \vee Z[s] \wedge \bigwedge_{\substack{s,s'\in X\\s(\overline{x})=s'(\overline{x})\\s(y)\neq s'(y)}} \neg Y[s] \vee \neg Y[s'] \wedge \bigwedge_{\substack{s,s'\in X\\s(\overline{z})=s'(\overline{a})\\s(w)\neq s'(w)}} \neg Z[s] \vee \neg Z[s'] \\
 & \wedge \bigwedge_{\substack{s,s'\in X\\s(t)=s'(t)}} Y[s] \rightarrow Y[s'] \wedge \bigwedge_{\substack{s,s'\in X\\s(t)=s'(t)}} Z[s] \rightarrow Z[s']
\end{align*}
It is now quite obvious that the following statements are equivalent for a team $X$:
\begin{enumerate}
\item $X\models \dep(\overline{x},y)\vee_t^b \dep(\overline{z},w)$;
\item $\Psi_X$ is satisfiable.
\end{enumerate}
Consequently, $\MC(\varphi)$ is in $\NLOGSPACE$.
To capture strict block disjunction $\vee_t$, one has to add the following clauses to the above formula:
$
\bigwedge_{s\in X} \neg Y[s] \vee \neg Z[s]$. 
\end{proof}

% Furthermore, we will use the following terminology:
% \begin{itemize}
% \item The variables $x_1,\ldots,x_m, z_1,\ldots,z_n$
% are called \emph{independent} variables.
% \item The variables $y$ and $w$ are called \emph{dependent} variables.
% \end{itemize}

 We will classify  the complexity of the model-checking problem for block disjunctions of two dependence atoms.  This classification will be a trichotomy along the lines of $\NLOGSPACE$-completeness, $\LOGSPACE$-completeness, and membership in $\FO$. We now make precise what
membership in $\FO$ means.

\begin{definition} \label{dfn:FO}
Let $\varphi$ be a disjunction or a block disjunction of two dependence atoms with $n$ variables in total. We say that the \emph{model-checking problem for $\varphi$ is in $\FO$} if there a $\FO$-formula 
$\varphi^*$ over a vocabulary with a $n$-ary relation symbol $R$ such that for every team $X$ on a set $A$, we have that
 $X$ satisfies  $\varphi$ if and only if
the structure ${\bf A}=(A,X)$ satisfies $\varphi^*$, where $X$ interprets the relation symbol $R$ on ${\bf A}$.
\end{definition}

We are now ready to state the main result of this paper.
%\arnaud{Modified statement to take constancy atoms into account.}

\begin{theorem}\label{thm:class-general}
Let $\varphi$ be a block disjunction of the form $\dep(x_1,\ldots,x_m,y) \vee^b_{t} \dep(z_1,\ldots,z_n, w)$, where $m,n\in \mathbb{N}$ and $t$ is one of the variables occurring in this disjunction. Then the following statements are true.
\begin{enumerate}
\item If $t$ has an independent occurrence in $\varphi$ or if $\min(m,n)=0$,
then $\MC(\varphi)$ is in $\FO$.
\item If $\varphi$ has the form
$\dep(x_1,\ldots,x_m,y) \vee^b_y \dep(x_1,\ldots,x_m,y)$ with  $m\geq 1$, then $\MC(\varphi)$ is
$\LOGSPACE$-complete.
\item In all other cases, $\MC(\varphi)$ is $\NLOGSPACE$-complete.
\end{enumerate}
\end{theorem}

As an immediate consequence of Theorem \ref{thm:class-general}, we obtain the following complexity-theoretic trichotomy for  the model-checking problem for block disjunctions of two \emph{unary} dependence atoms, i.e., dependence atoms of the form $\dep(x,y)$, where $x$ is a single variable.

\begin{corollary} \label{cor:unary-trichotomy}
Let $\varphi$ be a block disjunction  of two unary dependence  atoms. Then the following statements are true:
\begin{enumerate}
\item If $\varphi$  has the form
$\dep(x,y) \vee^b_x \dep(z,w)$, then
$\MC(\varphi)$ is in $\FO$.
\item If   $\varphi$   has the form
$\dep(x,y) \vee^b_y \dep(x,y)$, then
$\MC(\varphi)$ is  $\LOGSPACE$-complete.
\item In all other cases, $\MC(\varphi)$ is  $\NL$-complete.
\end{enumerate}
\end{corollary}
It is instructive to compare and contrast Corollary \ref{cor:unary-trichotomy} with the complexity-theoretic trichotomy for the model-checking problem for  disjunctions of two unary dependence atoms in \cite{FKM-CSL-2026}.

\begin{theorem} \emph{\cite[Theorem 26]{FKM-CSL-2026}} \label{thm:trich-unblocked}
Let $\varphi$ be a disjunction of two unary dependence  atoms. Then the following statements are true:
    \begin{enumerate}
        \item If $\varphi$ has one of the forms $\dep(x,y)\lor\dep(z,w)$, $\dep(x,z)\lor\dep(y,z)$, $\dep(x,y)\lor\dep(y,z)$, then $\MC(\varphi)$ is $\NL$-complete.
        \item If $\varphi$ has the form $\dep(x,y)\lor\dep(y,x)$, then $\MC(\varphi)$ is $\LOGSPACE$-complete.
        \item In all other cases,  $\MC(\varphi)$ is in $\FO$.
    \end{enumerate}
\end{theorem}
While both Corollary \ref{cor:unary-trichotomy}
and Theorem \ref{thm:trich-unblocked} are about complexity-theoretic trichotomies, the boundaries of these trichotomies are dramatically different, as also discussed in the Introduction. In particular, $\MC(\dep(x,y)\lor\dep(z,w))$  in $\NLOGSPACE$-complete, while  $\MC(\dep(x,y)\lor^b_x\dep(z,w))$ is in $\FO$. Furthermore, $\MC(\dep(x,y) \vee \dep(x,y))$ is in $\FO$, while $\MC(\dep(x,y) \vee^b_y \dep(x,y))$ is $\LOGSPACE$-complete.

The rest of this section is devoted to the proof of Theorem \ref{thm:class-general}. 

\subsection{The first-order  cases}\label{subsec:fo cases}

We first address the case in which the block variable   has an independent occurrence.

\begin{lemma} \label{lem: FO-suff-general} If $\varphi$ is a  block disjunction of the form $\dep(x_1,\ldots,x_m,y) \vee^b_{x_i} \dep(z_1,\ldots,z_n, w)$ and $1\leq i\leq m$, then $\MC(\varphi)$ is in $\FO$.
 \end{lemma}

%\begin{highlight}
%\arnaud{Proof adapted below. Required to introduce $W'$. Hope it is correct.}
\begin{proof}
%Consider a block disjunction of the form
%$\dep(x,y) \vee^b_x \dep(u,v)$ where $u, v$ may be equal to $x$ or to $y$. 
Let $X$ be team and let 
\begin{align*}
& W=\{s\in X: \exists s'\in X\mbox{ such that } s(\overline{x}) = s'(\overline{x}) \wedge s(y)\not = s'(y)\} \\
& W'=W\cup \{s: \exists s'\in W\mbox{ such that }  s(x_i)=s'(x_i)\}
\end{align*}

%$$W=\{s\in X: \mbox{there is $s'\in X$ such that $s(\overline{x}) = s'(\overline{x})$ and $s(y)\not = s'(y)$}\}.$$

\noindent{\emph{Claim:}} The following statements are equivalent:
\begin{enumerate}
\item $X\models \dep(\overline{x},y)\vee_{x_i}^b \dep(\overline{z},w)$.
\item $W' \models \dep(\overline{z},w)$.
\end{enumerate}
Assume first that $X\models \dep(\overline{x},y)\vee_x^b \dep(\overline{z},w)$. Then there are two subteams $Y$ and $Z$
of $X$ such that $X=Y\cup Z$, $Y\models \dep(\overline{x},y)$, $Z\models \dep(\overline{z},w)$, and $Y$ and $Z$ are $x_i$-blocks.
If $s\in W'$, then there is an assignment $s'\in W$ (not necessarily different from $s$) and an assignment $s''\in X$ such that $s(x_i)=s'(x_i)$, $s'(\overline{x})=s''(\overline{x})$ and $s'(y)\not =s''(y)$. Since $Y\models \dep(\overline{x},y)$, we must have that $s'\in Z$ or $s''\in Z$. Since $Z$ is an $x_i$-block, we must have that
both $s,s'$ and $s''$ are in $Z$; in particular, we have that $s$ is in $Z$. Therefore, $W'\subseteq Z$. Since 
$Z\models \dep(\overline{z},w)$, it follows that $W'\models \dep(\overline{z},w)$.

Next, assume that $W'\models \dep(\overline{z},w)$. Split $X$ to 
$Y=X\setminus W'$ and $Z=W'$. Then, $Y\models \dep(\overline{x},y)$ because there is no $s$ in $Y$ for which there is some $s'\in X$ such that $s(\overline{x})=s'(\overline{x})$ and $s(y)\not = s'(y)$. Furthermore, $Z=W' \models \dep(\overline{z},w)$ by hypothesis. Finally, both $Y$ and $Z$ are $x_i$-blocks by construction, hence $X\models \dep(\overline{x},y)\vee_{x_i}^b \dep(\overline{z},w)$.

Note that $W$ and $W'$  are definable respectively by the existential $\FO$-formulas $\psi(s,X)$, $\psi'(s,X)$
\begin{align*}
& \psi(s,X)=  X(s) \land \exists s' (s(\overline{x})=s'(\overline{x})\land s(y)\not = s'(y)) \\
& \psi'(s,X)=  \psi(s,X) \lor \exists s' (s(x_i)=s'(x_i) \land \psi(s',X))
\end{align*}
%$$ X(s) \land \exists s' (s(\overline{x})=s'(\overline{x})\land s(y)\not = s'(y)).$$
It follows that the model-checking problem for the dependence logic formula $\dep(\overline{x},y)\vee_{x_i}^b \dep(\overline{z},w)$ is in $\FO$, because the following statements are equivalent for a team $X$:

 (1)~ $X\models \dep(\overline{x},y)\vee_{x_i}^b \dep(\overline{z},w)$.

(2)~ $\forall s \forall s'((\psi'(X,s) \land  \psi'(X,s') \land s(\overline{z})=s'(\overline{z}))\rightarrow s(w)=s'(w)).$ 
%Note that the above formula is actually a universal $\FO$-formula $\theta(X)$, since $\psi(X,s)$ is  an existential $\FO$-formula and both occurrences of $\psi(X,S)$ are in the antecedent of an implication.
%\end{proof}
% \end{highlight}
 \end{proof}
 We now consider the case in which at least one of the dependence atoms is a constancy atom, i.e., the formula is of the form $\dep(x) \vee^b_t \dep(y_1,\ldots,y_m,z)$ or of the form $\dep(x) \vee^b_x \dep(y)$. A perusal of the possible cases leads to the following list:

\begin{enumerate}
\item~\label{constancy:0}  $\dep(x) \vee^b_x \dep(x)$
\item~\label{constancy:1}  $\dep(x) \vee^b_x \dep(z)$
\item~\label{constancy:2}  $\dep(x) \vee^b_x \dep(y_1,\ldots,y_m,z)$
\item~\label{constancy:3}  $\dep(x) \vee^b_{y_i} \dep(y_1,\ldots,y_m,z)$, where  $1\leq i\leq m$.
\item~\label{constancy:4}  $\dep(x) \vee^b_z \dep(y_1,\ldots,y_m,z)$.
\end{enumerate} 

The model-checking problem for Case~(\ref{constancy:3}) is in $\FO$ by Lemma~\ref{lem: FO-suff-general}.  For Cases~(\ref{constancy:0}),~(\ref{constancy:1}), and~(\ref{constancy:2}), the model-checking problem is shown to be in $\FO$ by combining   Lemma~\ref{lem:x-block-constancy}  below with  the fact that the model-checking problems for the  corresponding ``unblocked'' disjunctions are in $\FO$, as proved in \cite[Theorem 29]{FKM-CSL-2026}.

\begin{restatable}{lemma}{blockconst}\label{lem:x-block-constancy}
%\begin{lemma}~\label{lem:x-block-constancy}
If $\dep(x)\vee^b_x \dep(\tu y,z)$ is a block disjunction, where $\tu y=y_1,...,y_m$ and  $m\geq 0$, 
%and the variables
%$y_1,...,y_m,,z$ may be equal to $x$ or to each other. 
%(thus,  $\dep(\tu y,z))$ could be one of the  constancy atoms $\dep(x)$ and $\dep(y_i)$, for some $i\leq m$). 
then 
$\MC(\dep(x)\vee^b_x \dep(\tu y,z))$ is 
equivalent to $\MC(\dep(x)\vee  \dep(\tu y,z))$, hence it is in $\FO$.
%and, in fact, it is 
%definable by a universal $\FO$-formula.
%\end{lemma}
\end{restatable}

\begin{proof}
Let $X$ be a team with domain $\{x,y_1,...,y_m,z\}$. We will show that the following statements are equivalent:
\begin{enumerate}
    \item[(1)] 
    $X\models \dep(x)\vee^b_x \dep(\tu y,z)$.
   
    \item[(2)] $X\models \dep(x)\vee \dep(\tu y,z)$; 
\end{enumerate}
The direction $(1) \Longrightarrow (2)$ is obvious, so we focus on the direction $(2) \Longrightarrow (1)$. 

Assume that $X\models \dep(x) \vee \dep(\tu y,z)$. Then there are two subteams $Y$ and $Z$ of $X$ such that $X=Y\cup Z$, $Y\models \dep(x)$ and $Z\models \dep(\tu y,z)$. Since $Y\models \dep(x)$, we have that there is a constant value $a$ such that all the entries in the $x$-column of $Y$ are equal to $a$. 
If $x\not = y_i$, for all $i\leq m$ and $x\not = z$, then the subteams $Y$ and $Z$ witness also the fact
that $X\models \dep(x)\vee^b_x \dep(\tu y,z)$. 
So, assume that $x=y_i$, for some $i\leq m$ (the case in which  $x=z$ is similar).  If $Z$ contains  assignments $s$ such that $s(x)=a$, then move all such assignments to $Y$. Let $Y'$ and $Z'$ be the resulting teams. Then $Y'$ is a $x$-block, $Y'\models \dep(x)$, and $Z'\models \dep(y_i,z)$ by downward closure. Thus, $Y'$ and $Z'$ witness the fact that $X\models \dep(x)\vee^b_x \dep(y_i,z)$. Since, as shown in \cite{FKM-CSL-2026}, $\MC(\dep(x) \vee \dep(\tu y, z))$ is in  $\FO$, it follows that $\MC(\dep(x) \vee^b_x \dep(\tu y, z))$ is in $\FO$.
\end{proof}

Finally, the model-checking problem for Case~(\ref{constancy:4}) is in $\FO$ according to the next lemma.

%\begin{lemma}\label{lem:FO-constancy-0}
\begin{restatable}{lemma}{blockconstwo}\label{lem:FO-constancy-0}
$\MC(\dep(x) \vee^b_z \dep(y_1,\ldots,y_m,z))$,  $m\geq 1$,  is in $\FO$.
%(even if $m=1$ and $y_1=x$).
%\end{lemma}
\end{restatable}

\begin{proof}
%If a team $X$ satisfies  $\dep(x) \vee^b_z \dep(\tu y,z)$ then it must also satisfy $\dep(x) \vee \dep(\tu y,z)$. For this, it is equivalent to state that there exists a value $a\in A$ such that every pairs of assignments $s_1,s_2$ whose $x$-coordinate is different from $a$ must be compatible for $\dep(\tu y,z)$. 
%\phokion{we have not defined the term ``compatible''.}
%To deal with the extra constraint on the $z$-blocks, one should rephrase a bit the criterion: one has to look at pairs of assignments $s_1,s_2$ such that their $x$-coordinate is different from $a$ or when it is equal to $a$, $s_1$ (similarly for $s_2$) has a corresponding assignment $s$ with $s(x)\neq a$ and $s(z)=s_1(z)$ i.e. a $s$ that would not be part of the constant block on $x$ but which also breaks the $z$-block condition with either $s_1$ or $s_2$. 

Let $\theta(s,u,X)$ be the following first-order formula:
\[
s(x)\neq u \vee \exists s'\in X \ (s'(x)\neq u \wedge s(z)=s'(z))
\]
Furthermore, let $\varphi(s)$ be the following first-order formula:
%
%\[ (\forall s_1\ \theta(s_1,s(x),X))(\forall s_2\ \theta(s_2,s(x),X)) \ s_1(\tu y)=s_2(\tu y) \rightarrow s_1(z)=s_2(z)
%\]
%\phokion{I cannot parse this %formula. I think it should be
\[ \forall s_1  \forall s_2 \big ( (\theta(s_1,s(x),X) \wedge   \theta(s_2,s(x),X)  \wedge  s_1(\tu y)=s_2(\tu y)) \rightarrow s_1(z)=s_2(z)\big )
\]

We claim that the following statements are  equivalent for a team $X$:
\begin{enumerate}
    \item $X\models \dep(x) \vee^b_z \dep(\tu y,z)$;
    \item  $X\models \dep(\tu y,z)$ or  $\exists s (\ X(s) \wedge \varphi(s))$.
\end{enumerate}

Suppose first that $X\models \dep(x) \vee^b_z \dep(\tu y,z)$. Then, there exists a partition of $X$ into $Y,Z$ such that $Y\models \dep(x)$ and $Z\models \dep(\tu y,z)$ such that $Y,Z$ are $z$-blocks. Without loss of generality, we may assume that $Y$ is not empty (otherwise,   $X\models \dep(y,z)$). Let $a$ be the constant value of $x$ in $Y$ and let $s_0\in Y$ such that $s_0(x)=a$. 
Again without loss of generality, we may assume that $Y$ and $Z$ are disjoint or, equivalently, that  $Z=X\setminus Y$. 
This is so because if a tuple $(a,\tu b,c)$ is in $Y\cap Z$, then, since  $Z$ is a  $z$-block, every tuple of the  $(a,\tu b',c)$ in $Y$
must also be in $Z$, hence we can remove from $Y$ all tuples of the form $(a,\tu b',c)$.
 Now, since   $Z$ is a $z$-block and $Z=X\backslash Y$, we have that each assignment  $s\in Z$ satisfies also the formula $\theta(s,u,X)$; the reason is that  $Z$ contains all $s$ such that $s(x)\neq a$ (because $Z=X\backslash Y$),   but it also contains all $s$ with $s(x)=a$ for which there is a $s'$ with $s'(x)\neq a$ and $s(z)=s'(z)$ (because $Z$ is a  $z$-block). Hence $\varphi(s_0)$ is true.

In the other direction, 
if $X\models \dep(\tu y,z)$, then the implication $(2) \Longrightarrow (1)$ holds trivially. So, 
suppose that $\exists s \ X(s) \wedge \varphi(s)$ holds. Let $s_0\in X$ such that $\varphi(s_0)$ is true and let $a=s_0(x)$. Let $Z=\{s: \theta(s,a,X)\}$. 
%By definition $Z$ is a $z$-block: every $s\in Z$ drag into $Z$ all other assignments $s'$ with $s(z)=s'(z)$.
%{\color{red}I think that the claim that $Z$ is a $z$-block needs some explanation. Here it is.}
We claim that $Z$ is a $z$-block. Assume that $s\in Z$ and $s^*\in X$ is such that $s(z)=s^*(z)$. We have to show that $s^*$ satisfies $\theta(s^*,a,X)$. If $s^*(x)\not = a$, then $\theta(s^*,a,X)$ holds. Suppose then that $s^*(x)=a$. If $s(x)\not = a$, then $s^*$ satisfies $\exists s'\in X \ (s'(x)\neq a \wedge s(z)=s'(z))$ by taking $s'$to be $s$. If $s(x)=a$, then there is some $s'$ such that
$\exists s'\in X \ (s'(x)\neq a \wedge s(z)=s'(z))$. Since $s(z)=s^*(z)$, we can use $s'$ to witness that $\theta(s^*,a,X)$ holds.
Since $\varphi(s_0)$ is true, we have that $Z\models \dep(\tu y,z)$. Let $Y=X\backslash Z$. Every $s\in Y$ is such that $s(x)=a$, so $Y\models \dep(x)$. Since $Z$ is a $z$-block and $Y=X\backslash Z$, we have that $Y$ is obviously a $z$-block too.  
\end{proof}

\subsection{A case analysis.}~\label{subsec:case analysis}

We will now examine the remaining cases. We start with  a (tedious) case analysis. Using commutativity of disjunction, symmetries, and renaming of variables, %only 
nine cases remain at the conclusion of this analysis. We then introduce  graph-theoretic notions associated with teams and block disjunctions that will allow us to give 
%simpler proofs and, in particular to give 
a 
%totally uniform 
unified proof for all $\NL$-hard cases ($8$ out of the $9$ cases).

We have to analyze the cases in which $\varphi$ is a block disjunction of the form
$$\dep(x_1,\ldots,x_m,y) \vee^b_t \dep(z_1,\ldots,z_n,w), \text{where}$$  $m\geq 1$, $n\geq 1$,    $t\in \{y,w\}$, and the variable $t$ has no independent occurrence (i.e., $t$ is not among the variables $x_1,...,x_m,z_1,...,z_n$). 
%\phokion{Does not the last phrase about $t$ not being independent follow from the fact that $t$ is $y$ or $w$?
%
%Sorry, I see now. A variable can be both dependent and independent if we have non-unary atoms. This is bad, we probably need to refine the terminology.}

%\smallskip

%%%%%% definition of counter

%%%%%%

\noindent{\bf Case 1:} $\{x_1,\ldots,x_m\}=\{z_1,\ldots,z_n\}$. %, i.e., the variables $x_1,\ldots,x_m$ coincide with variables $z_1,\ldots,z_n$. 
So, we have a block disjunction of the form 
 
 \centerline{$\dep(x_1,\ldots,x_m,y) \vee^b_t \dep(x_1,\ldots,x_m,w)$.}
 
 The following cases have to be considered

 \begin{enumerate}[leftmargin=32px,label={(\bfseries 1.\arabic*)}]
 \item $y=w$: this case corresponds to the second item of Theorem~\ref{thm:class-general}. %is already solved by  Lemma \ref{lem:L-complete-general}: it is $\LOGSPACE$-complete.
 \item $y\not =w$: clearly, considering $t=y$ is equivalent to considering $t=w$. So, only the case $t=y$ needs to be considered.% i.e. the case

 %\[
 %\dep(x_1,\ldots,x_m,y) \vee^b_y \dep(x_1,\ldots,x_m,w)
 %\]
 \end{enumerate}

%\smallskip

\noindent{\bf Case 2:} 
$\{x_1,\ldots,x_m\} \subset \{z_1,\ldots,z_n\}$. Without loss of generality, we may assume that  $$\{x_1,\ldots,x_m\} = \{z_1,\ldots,z_m\}.$$ So, up to symmetry, we have a block disjunction in which one of the following holds:
\begin{enumerate}[leftmargin=32px,label={(\bfseries 2.\arabic*)}]
\item\label{item:case analysis 2.1} $y\not = w$ and $t=y$. Since $t$ has no independent occurrences, we have that $t\not\in\{z_{m+1},...,z_n\}$.
%$\dep(x_1,\ldots,x_m,y) \vee^b_y \dep(x_1,\ldots,x_m,z_{m+1},\ldots,z_n,w)$, where $y\not = w$.

\item\label{item:case analysis 2.2}  $y=w$ %$\dep(x_1,\ldots,x_m,y) \vee^b_y \dep(x_1,\ldots,x_m,z_{m+1},\ldots,z_n,y)$.

\item $y\not = w$ and $t=w$. Since the dependence atoms are not trivial, we have that $y\not\in\{z_1,\ldots,z_m\}$. But there are still two subcases depending on whether $y$ belongs to $\{z_{m+1},\ldots, z_n\}$ or not. Since disjunction is commutative, up to renaming of variables, these two cases will be covered by forthcoming cases~\ref{item:case analysis 3.1} and~\ref{item:case analysis 3.2}, thus they  need not be considered separately.
\end{enumerate}
%\smallskip

%\begin{highlight} I have the impression we should have also the following case complementing Case 2.

 \noindent{\bf Case 3:}   $\{x_1,\ldots,x_m\} \supset \{z_1,\ldots,z_n\}$. Without loss of generality, we set $\{x_1,\ldots,x_n\}= \{z_1,\ldots,z_n\}$. We have a block disjunction in which one of the following holds:

 \begin{enumerate}[leftmargin=32px,label={(\bfseries 3.\arabic*)}]
    \item\label{item:case analysis 3.1}   $y\not=  w$, $t=y$ and $w\not\in \{x_{n+1},\ldots, x_m\}$. Since the dependence atoms are not trivial, we already know that $w\not\in \{x_1,...,x_n\}$.
    
    %$\dep(z_1,\ldots,z_n,x_{n+1},\ldots, x_m, y) \vee^b_y \dep(z_{1},\ldots,z_n,w)$, where $y\not=  w$ and $w\not\in \{x_{n+1},\ldots, x_m\}$..

    \item\label{item:case analysis 3.2} $y\not = w$, $t=y$ and $w\in \{x_{n+1},\ldots, x_m\}$ 
    %$\dep(z_1,\ldots,z_n,x_{n+1},\ldots, x_m, y) \vee^b_y \dep(z_{1},\ldots,z_n,w)$, where $y\not = w$ and $w\in \{x_{n+1},\ldots, x_m\}$.
    \item $y\not = w$, $t=w$. Similarly as above, we know that $w\not\in\{x_1,\ldots,x_n\}$ and the two subcases depending on whether or not  $w$ belongs to $\{x_{n+1},\ldots, x_m\}$  are covered (by commutativity and renaming of variables) by cases~\ref{item:case analysis 2.1} and~\ref{item:case analysis 2.2}, thus they need not be considered. 
 \end{enumerate}
%\end{highlight}
%\smallskip

%\noindent{\bf Case 3:}
%$\{x_1,\ldots,x_m\} \not \subseteq \{z_1,\ldots,z_n\}$ and 
%$\{z_1,\ldots,z_n\} \not \subseteq \{x_1,\ldots,x_m\}$. Assume that $x_i\not \in \{z_1,\ldots,z_n\}$ 
%and $z_j \not \in \{x_1,\ldots,x_m\}$. So, up to symmetry,  we have a block disjunction of one of the following forms 
%\begin{enumerate}
%
%\item $\dep(x_1,\ldots,x_i, \ldots, x_m,y) \vee^b_y \dep(z_1,\ldots,z_j,\ldots ,z_n, w),$
%where $y\not = w$;
%\item $\dep(x_1,\ldots,x_i\ldots, x_m,y) \vee^b_w \dep(z_1,\ldots,z_j\ldots, z_n, w),$
%where $y\not = w$;
%\item $\dep(x_1,\ldots,x_i,\ldots ,x_m,y) \vee^b_y \dep(z_1,\ldots,z_j, \ldots, z_n, y)$.
%\end{enumerate}
%
%The model-checking problem for these three block disjunctions should be $\NLOGSPACE$-complete via a first-order reduction and Lemma \ref{lem:no-common-vas} for the first two and  Lemma \ref{lem:sink} for the last one.
%
%\begin{highlight}

\noindent{\bf Case 4:}
$\{x_1,\ldots,x_m\} \not \subseteq \{z_1,\ldots,z_n\}$ and 
$\{z_1,\ldots,z_n\} \not \subseteq \{x_1,\ldots,x_m\}$. Let $\bar t=t_1,\ldots,t_h$ where $\{t_1,...,t_h\}=\{x_1,\ldots,x_m\} \cap \{z_1,\ldots,z_n\}$. 
%W.l.o.g. let $\bar x=\bar x'\bar t$ and $\bar z=\bar z'\bar t$ with $\bar x'=x_{h+1},\ldots,x_m$ and $\bar z'=z_{h+1},\ldots,z_n$.  
Then we have a block disjunction in which one of the following holds: 

\begin{enumerate}[leftmargin=32px, label={(\bfseries 4.\arabic*)}]
\item\label{item:case analysis 4.1} $y\not = w$, $t=y$ and $w\not\in\{x_{h+1},\ldots,x_m\}$
%$\dep(\bar x',\bar t,y) \vee^b_y \dep(\bar z',\bar t, w),$ where $y\not = w$ and $w\not\in\{x_{h+1},\ldots,x_m\}$. 

\item\label{item:case analysis 4.2} $y\not = w$, $t=y$ and $w\in\{x_{h+1},\ldots,x_m\}$.
%$\dep(\bar x',\bar t,y) \vee^b_y \dep(\bar z',\bar t, w),$ where $y\not = w$ and $w\in\{x_{h+1},\ldots,x_m\}$.
\item  $y=w$ %$\dep(\bar x',\bar t,y) \vee^b_y \dep(\bar z',\bar t, y)$.
\item $y\not = w$, $t=w$. Again, two cases appear depending whether  or not $w$ belongs to $\{z_{h+1},\ldots,z_n\}$. They are covered respectively by cases~\ref{item:case analysis 4.2}  and~\ref{item:case analysis 4.1} 
%\item $y\not = w$, $t=w$ and $w\in\{z_{h+1},\ldots,z_n\}$ covered by Case~\ref{item:case analysis 4.2} 
\end{enumerate}

To summarize, only the case $t=y$ as a block variable need to be considered, hence we deal with the cases in which $\varphi$ is a block disjunction of the form
$$\dep(x_1,\ldots,x_m,y) \vee^b_y \dep(z_1,\ldots,z_n,w),$$ where $m,n\geq 1$ and  one of the following holds for the sets $\{x_1,\ldots,x_m\}$ and
$\{z_1,\ldots,z_n\}$ of independent occurrences and for the variables $y$ and $w$:

   \begin{enumerate}
    \item $\{x_1,\ldots,x_m\}=\{z_1,\ldots,z_n\}$ and $y= w$ 
    %\item $\dep(x,y)\vee^b_y \dep(z,w)$
    \item $\{x_1,\ldots,x_m\}=\{z_1,\ldots,z_n\}$ and $y\neq w$ %(unary counterpart: $\dep(x,y)\vee^b_y \dep(x,w)$).
    \item $\{x_1,\ldots,x_m\} \subset \{z_1,\ldots,z_n\}$ and $y\neq w$  %(unary counterpart: $\dep(x,y)\vee^b_y \dep(x,w)$).
    \item $\{x_1,\ldots,x_m\} \subset \{z_1,\ldots,z_n\}$ and $y=w$ %(unary counterpart: $\dep(x,y)\vee^b_y \dep(z,y)$)
    \item $\{x_1,\ldots,x_m\} \supset \{z_1,\ldots,z_n\}$, $y\neq w$, and  $w\not\in \{x_1,...,x_m\}$ %(unary counterpart: $\dep(x,y)\vee^b_y \dep(x,w)$).
    \item $\{x_1,\ldots,x_m\} \supset \{z_1,\ldots,z_n\}$, $y\neq w$, and $w\in \{x_1,...,x_m\}$
    \item $\{x_1,\ldots,x_m\} \not \subseteq \{z_1,\ldots,z_n\}$,  $\{z_1,\ldots,z_n\} \not \subseteq \{x_1,\ldots,x_m\}$, $y\neq w$,   $w\not\in\{x_1,...,x_m\}\backslash \{z_1,...,z_n\}$ %(unary counterpart: $\dep(x,y)\vee^b_y \vee^b_y \dep(z,w)$)
    \item $\{x_1,\ldots,x_m\} \not \subseteq \{z_1,\ldots,z_n\}$,  $\{z_1,\ldots,z_n\} \not \subseteq \{x_1,\ldots,x_m\}$, $y\neq w$,  $w\in\{x_1,...,x_m\}\backslash \{z_1,...,z_n\}$ 
    \item $\{x_1,\ldots,x_m\} \not \subseteq \{z_1,\ldots,z_n\}$, $\{z_1,\ldots,z_n\} \not \subseteq \{x_1,\ldots,x_m\}$,   $y= w$. %(unary counterpart $\dep(x,y)\vee^b_y \dep(z,y)$)
   \end{enumerate}

   The first case will be shown to be $\LOGSPACE$-complete, while all the other cases will be addressed in a unified manner and will be shown to be  $\NL$-complete. 

 \subsection{The structure of forbidden patterns}\label{subsec: structure of forbidden patterns}  

We will show that, 
if a block disjunction $\varphi$ falls in one of the preceding cases (2)-(9), then  $\MC(\varphi)$
is $\NLOGSPACE$-complete. As a stepping stone, we will establish a broad sufficient condition for the model-checking problem $\MC(\varphi)$ to be $\NL$-hard. For this, we will  introduce the notion of the graph of forbidden patterns of a team $X$ with respect to a block disjunction; this new notion will capture the essence of constraints that are block disjunction of two dependence atoms.

Let $X$ be a team and let $b$ be a value that the variable $y$ takes in $X$ (i.e., $s(y)=b$, for at least one assignment $s\in X$). We write $\bl(b)$ to denote the $y$-block of $b$ in $X$, i.e.,
$\bl(b) = \{s\in X: s(y) = b\}$. In this case, 
 $b$ is called a $y$-block value.

\begin{definition} \label{defn:forbidden}
Let $\varphi$ be a block disjunction of the form
$\dep(\overline{x},y) \vee^b_y \dep(\overline{z},w)$.
If $X$ is a team, then the \emph{structure of forbidden patterns for $X$ with respect to $\dep(\overline{x},y) \vee^b_y \dep(\overline{z},w)$} is the structure
$G=(V,E_{\overline{x}y}, E_{\overline{z},w})$, where
$E_{\overline{x}y}$ and  $E_{\overline{z},w}$ are two binary relations on $V$ such that the following hold:
\begin{itemize}
\item $V=\{b_1,\ldots,b_k\}$ is the set of the $y$-block values of $X$. 
 \item $E_{\overline{x}y}(b_i,b_j)$ holds if and only if 
there exist assignments $s_1 \in \bl(b_i)$ and  $s_2\in \bl(b_j)$ such that $s_1(\overline{x})=s_2(\overline{x})$ and $s_1(y)\neq s_2(y)$.
\item $E_{\overline{z}w}(b_i,b_j)$ holds if and only if there exist assignments $s_1 \in \bl(b_i)$ and  $s_2\in \bl(b_j)$ such that $s_1(\overline{z})=s_2(\overline{z})$ and $s_1(w)\neq s_2(w)$
    \end{itemize}
\end{definition}

An edge $E_{\overline{x} y}(b_i,b_j)$ means that the blocks $\bl(b_i)$ and $\bl(b_j)$ are incompatible for $\dep(\overline{x},y)$. Hence, no two assignments from these two blocks  can  be put together in a team satisfying $\dep(\overline{x},y)$. %Note that this situation might happen even when there exists a unique pair $s_1\in B_1$, $s_2\in B_2$ that breaks the dependency $\dep(x,y)$. 
%When $b_i=b_j$, the self-loop indicates that the incompatibility is within the block. An analogous statement holds for  $E_{\overlin{z}w}(\bl(b_i),\bl(b_j))$. 

\begin{definition}[realizability]~\label{defn:realizability}
 Let $G=(V,E_{\overline{x},y}, E_{\overline{z}w})$ be a structure, where $E_{\overline{x}y}$ and  $E_{\overline{z},w}$ are binary relations on $V$.
We say that a team $X$ \emph{realizes the structure $G$} if $G$ is (isomorphic to) the structure of forbidden patterns for $X$ with respect to $\dep(\overline{x},y) \vee^b_y \dep(\overline{z},w)$.
\end{definition}

\begin{example}
Here is an example that yields  $E_{zw}(b_1,b_1)$ with $t=y$ and $\bl(b_i)=\{s_1,s_2\}$:

\[
 \begin{array}{c|c|c|c|c|}\cline{2-5}
  & x & y & z & w \\ \cline{2-5} \cline{2-5}
 s_1 & - & 1 & b_1 & c_1 \\ \cline{2-5}
 s_2 & - & 1 & b_1 & c_2 \\ \cline{2-5}
 \end{array}
 \]
\end{example}

\begin{example}
For the team $X$ below and  for $t=y$, the constraint graph $G_X$ has edges  $E_{xy}(b_1,b_2)$, $E_{xy}(b_1,b_3)$,  $E_{zw}(b_2,b_3)$, $E_{zw}(B_1,B_1)$ with $\bl(b_1)=\{s_1,s_2\}$, $\bl(b_2)=\{s_3\}$, $\bl(b_3)=\{s_4,s_5\}$:

\begin{minipage}{0.4\textwidth}
 \[
 X: \ \begin{array}{c|c|c|c|c|}\cline{2-5}
  & x & y & z & w \\ \cline{2-5} \cline{2-5}
 s_1 & a_1 & 1 & b_1 & c_1 \\ %\cline{2-5}
 s_2 & a_2 & 1 & b_1 & c_2 \\ \cline{2-5}
 s_3 & a_2 & 2 & b_2 & c_3 \\ \cline{2-5}
 s_4 & - & 3 & b_2 & c_4 \\ %\cline{2-5}
 s_5 & a_1 & 3 & - & - \\ \cline{2-5}
 \end{array}
 \]   
\end{minipage}
\hfill
$G_X$: 
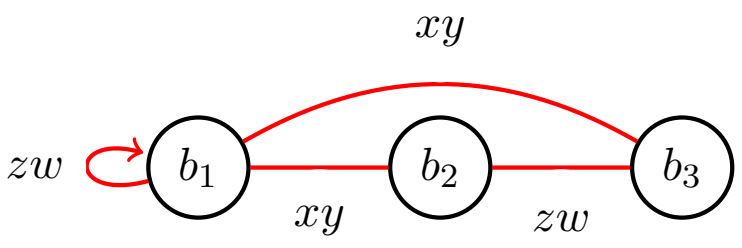
\begin{minipage}{0.4\textwidth}
%\begin{figure}[h]\label{}
  %\centering
  \begin{tikzpicture}[scale=0.8, transform shape, every node/.style={circle,fill=white},every edge/.style={draw=red,thick}]]
    %\tikzstyle{vertex} = [draw, circle, align=center, text width={width("$S_i$")+1.5pt}];
    \tikzstyle{vertex} = [draw, circle, thick, align=center];
    %\node[vertex,fill=black!10] (a) at (0,0) {$B_1$};
    %\node[vertex, fill=black!10] (b) at (0,2) {$B_2$};
    %\node[vertex, fill=black!10] (c) at (0,4) {$B_3$};
    \node[vertex] (b1) at (0,0) {$b_1$};
    \node[vertex] (b2) at (2,0) {$b_2$};
    \node[vertex] (b3) at (4,0) {$b_3$};
    \path[-] (b1) edge[loop left] node {$zw$} (b2);
    \path[-] (b1) edge node[below] {$xy$} (b2);
    \path[-] (b2) edge node[below] {$zw$} (b3);
    \path[-] (b3) edge[bend right] node[above] {$xy$} (b1);
  \end{tikzpicture}
%  \caption{}
%\end{figure}    
\end{minipage}

%One can see that $X\not\models \dep(x,y)\vee_y^b \dep(u,v)$. Suppose on the contrary that $X\models \dep(x,y)\vee_y^b \dep(u,v)$ and let $Y,Z\subseteq X$ be $t$-blocks such that  $Y\models \dep(x,y)$  and  $Z\models \dep(u,v)$. Then, $s_1,s_2$ can not be both in $Z$. So $s_1,s_2$ (which are in the same $y$-block) are in $Y$. This implies that $s_3$ is in $Z$ (not compatible to have $s_2$ and $s_3$ in $Y$). But then, $s_4$ is forced to be in $Y$  (not compatible to have $s_3$ and $s_4$ in $Z$). Since $s_5$ is in the same $y$-block as $s_4$, we have that $s_5$ is forced to be  in $Y$ too. But $s_5$ and $s_1$ can not both be  in $Y$. Thus, we have arrived at a  contradiction.
%It is easy to make the last example arbitrarily long. 
\end{example}

\begin{definition}[forbidden patterns structure]\label{defn:2CNF-forbidden}
  Let $\theta$ be a propositional formula in $2$-CNF with clauses $c_1,...,c_s$ and variables $p_1,...,p_k$, and such that no variable occurs twice in a clause.
  The \emph{forbidden patterns structure} for $\theta$
    is the structure $G=(B,E_{\bar x y},E_{\bar z w})$, where 
    $E_{\bar x y}$ and $E_{\bar z w}$ are two binary relations on $B$ such that the following hold:
    \begin{itemize}
        \item 
   $B=\{P_1,\dots,P_k,N_1,...,N_k\}$.
    \item For every variable $p_j$ of 
    $\theta$, we have the  edges $E_{\bar x y}(P_j, N_j)$ and $E_{\bar z w}(P_j, N_j)$. 
    
    This pair of edges is called 
    \emph{the variable gadget} $G_j^v$.
    \item For every clause $c_i=l_r \vee l_j$ of $\theta$, we have the edge
    %$E_{\bar x y}(C_i, L_k)$, $E_{\bar x y}(C_i, L_j)$, 
    $E_{\bar x y}(L_r, L_j)$, where  $L_r = P_r$ if $l_r=p_r$ and $L_r=N_r$ if $l_r=\neg p_r$ (and similarly for $L_j$).
    
    This edge is called the \emph{clause} gadget $G_i^c$.
\end{itemize}

\end{definition}

The following structural results can be proved.

\begin{lemma}\label{lem:realizability-reduction}
Let $\theta$ be a $2$-CNF formula and let $X$ be a team  that  realizes the forbidden patterns structure for $\theta$. Then the following statements are equivalent:
\begin{enumerate}
\item $\theta$ is satisfiable.
\item $X \models \dep(\bar x,y) \vee^b_y \dep(\bar z, w)$.
\end{enumerate}
\end{lemma}

%\begin{highlight}
    \begin{proof}
  Let $\theta$ be a propositional formula in $2$CNF with clauses $c_1,...,c_m$ and variables $p_1,...,p_n$. Let  $X$ be a team that realizes the forbidden patterns structure $G$ for $\theta$.  Suppose $X\models \dep(\bar x,y)\vee_y^b \dep(\bar z,w)$. Then there exists $Y,Z\subseteq X$ such that $Y \models \dep(\bar x,y)$, $Z\models \dep(\bar z,w)$, $Y\cup Z=X$ and $Y,Z$ are $y$-blocks.
For every $j\leq n$, all assignments of block $\bl(P_j)$ are in a different sub-teams than  assignments of block $\bl(N_j)$: the first are in $Y$, the others are in $Z$. 
Indeed, since $X$ realizes $G$, variable gadget $G_j^v$ implies that  there is  a pair of  assignments $s_0$, $s_0'$ (resp., $s_1$, $s_1'$) which are respectively in block $\bl(P_j)$ and $\bl(N_j)$ that falsify $\dep(\bar x,y)$ (resp., $\dep(\bar z, w)$) because these block vertices are linked by $\bar xy$ (resp., $\bar zw$) labelled edges. So, these two assignments must be in different sub-teams, one in Y, the other in Z. But because of the block condition, these are all  assignments of block $P_j$ and all assignments of block $N_j$ that must be part of different sub-teams.

As a consequence, parts $Y$ and $Z$  describe an assignment $I$ (where $Z$ is the opposite choice of values compared to $Y$). We will focus on the assignment described by $Z$ in the following: : for all $j\leq n$, $I(p_j)=1$ if $\bl(P_j)\subseteq Z$ and $I(p_j)=0$ if $\bl(N_j)\subseteq Z$. 
Now, for every $i\leq m$, clause gadget $G_i^c$ forces that $\bl(L_j),\bl(L_k)$ can not be both in $Y$, i.e,. that
%(all assignments in) $C_i$ in $Z$. Indeed, suppose $C_i$ in in $Y$, then the two literals, say, $L_j,L_k$ of $C_i$ are forced to be in $Z$ leading to a contradiction with the existence of the $E_{xz}$ edge between  $L_j$ and $L_k$. With $C_i$ in $Z$, 
at least one of $\bl(L_j),\bl(L_k)$ must be included in $Z$. Hence, each clause has at least a literal that is satisfiable according to the satisfying assignment described by $Z$.

Similarly, let $I:\{p_1,...,p_n\}\rightarrow \{0,1\}$ be a satisfying valuation for $\theta$ and let $X$ be a team realizing $G$ as above. By definition, its
 $y$-blocks of assignments are
$$\bl(P_1),...,\bl(P_n),\bl(N_1),..., \bl(N_n).$$ Let us consider  $Z=\{s: s\in \bl(P_j) \mbox{ s.t. } I(p_j)=1\} \cup \{s: s\in \bl(N_j) \mbox{ s.t. } I(p_j)=0\}$ and $Y=X\backslash Z$. A pair $s,s'\in X$ is said to be compatible for $\dep(\bar z,w)$ if $s(\bar z)=s'(\bar z)$ implies $s(w)=s'(w)$ (similarly for $\dep(\bar x,y)$), in other words if $\{s,s'\}\models \dep(\bar z,w)$. Let us consider $s,s'\in X$. By construction of $G$:

\begin{itemize}
    \item if  $s\in \bl(P_j)$, $s'\in \bl(N_j)$, for some $j\leq n$, then $s$ and $s'$ may be incompatible for $\dep(\bar x,y)$ and for $\dep(\bar z,w)$. But since $I$ is a valuation, it can not be that $s,s'$ are both in $Y$ (nor in $Z$). So $\{s,s'\}\models \dep(\bar x,y)$ and $\{s,s'\}\models \dep(\bar z,w)$
    \item if  $s\in \bl(L_j)$ and $s'\in \bl(L_k)$ such that $l_j\vee l_k$ is not a clause of $\theta$ then, again, $L_j$ and $L_k$ are not linked in $G$, and $s,s'$ can not break any of the dependencies.
    \item if  $s\in \bl(L_j)$ and $s'\in \bl(L_k)$ such that $l_j\vee l_k$ is a clause of $\theta$, then, there is a $\bar xy$-edge and no $\bar zw$-edge between $L_j$ and $L_k$. The absence of $\bar zw$-edge implies that $s,s'$ are compatible for $\dep(\bar z,w)$. Since $I$ is a satisfying assignment, at least one among $s,s'$ is in $Z$, hence, again,  $\{s,s'\}\models \dep(\bar x,y)$.
\end{itemize}

In all cases, it holds that for all $s,s'\in Y$, $\{s,s'\}\models \dep(\bar x,y)$ and for all $s,s'\in Z$, $\{s,s'\}\models \dep(\bar z,w)$. This implies $Y\models \dep(\bar x,y)$ and $Z\models \dep(\bar z,w)$. 
\end{proof}
%\end{highlight}

\begin{example}~\label{example:dep(x,y) or_y^b dep(x,z)}
 Let $\theta=(p_1\vee \neg p_2) \wedge (p_2\vee p_3) \wedge (p_1\vee  p_3)$.  Let $\varphi=\dep(x,y)\vee_y^b \dep(x,w)$, i.e., the case where  $n=m=1$ and $x=z$. 
 The  forbidden patterns structure $G=(B,E_{x y},E_{xw})$ for $\theta$ is as follows: $B=\{P_1,P_2,P_3,N_1,N_2,N_3\}$ with edges 
 $$E_{xy}=\{(P_1,N_1),(P_2,N_2),(P_3,N_3),(P_1,N_2),(P_2,P_3),(P_1,P_3)\}$$ and $$E_{xw}=\{(P_1,N_1),(P_2,N_2),(P_3,N_3)\}.$$ Note that vertices represent $y$-blocks. Let now $X$ be the following team:

\begin{enumerate}
    \item~\label{item 1 for dep(x,y) vee_y^b dep(x,z)} For every variable $p_j$, $j=1,2,3$,  create the assignments   $(j,  P_j, 1)$  and $(j,N_j, 2)$, where the positions are $(x,y,w)$.
    
    This construction realizes the $xy$-labelled and the  $xw$-labelled edges between $P_j$ and $N_j$ (the variable gadgets).

    \item~\label{item 2 for dep(x,y) vee_y^b dep(x,z)} For every clause $c_i$, $i=1,2,3$, that is the disjunction of the literals $(L_j \vee L_k)$, create the  assignments $(c_i, L_j, c_i)$ and $(c_i,L_k,c_i)$, where again the positions are $(x,y,w)$.
    
    These two assignments are incompatible for $\dep(x,y)$ and compatible for $\dep(x,w)$, as required by the clause gadgets. 
\end{enumerate}

The team $X$ realizes the graph $G$: apart implementing the variable and clauses gadgets, the use of fresh values ($j$, $c_i$) prevents any other incompatibility edges to appear.
Formula $\theta$ is satisfiable by, say, the valuation $I(p_1)=I(p_3)=1$, $I(p_2)=0$. Hence, $X$ must satisfy $\varphi$.
In Figure~\ref{fig:dep(x,y) or_y^b dep(x,z)}, the team $X$  and the split corresponding to $I$ are described.

\SetTblrInner{rowsep=0.5pt}

 \begin{figure}[ht]
%\centering
 \begin{minipage}{0.3\textwidth}
 \[
 X: \ \begin{tblr}{c|c|c|c|}\cline{2-4}
  & x & y & w \\ \cline{2-4} 
  & 1 & P_1 & 1 \\
  & c_1 & P_1 & c_1 \\
  & c_3 & P_1 & c_3 \\ \cline[dashed]{2-4}
  & 1 & N_1 & 2 \\ \cline[dashed]{2-4}
   & 2 & P_2 & 1 \\
   & c_2 & P_2 & c_2 \\ \cline[dashed]{2-4}
  & 2 & N_2 & 2 \\
  & c_1 & N_2 & c_1 \\ \cline[dashed]{2-4}
   & 3 & P_3 & 1 \\
   & c_2 & P_3 & c_2 \\
    & c_3 & P_3 & c_3 \\ \cline[dashed]{2-4}
  & 3 & N_3 & 2 \\ \cline{2-4}
\end{tblr}
 \]  
\end{minipage}  
\hfill
\begin{minipage}{0.3\textwidth}
    \[
 Y: \ \begin{tblr}{c|c|c|c|}\cline{2-4}
  & x & y & w \\  \cline{2-4}
  & 1 & N_1 & 2 \\ \cline[dashed]{2-4}
   & 2 & P_2 & 1 \\
   & c_2 & P_2 & c_2 \\ \cline[dashed]{2-4}
  & 3 & N_3 & 2 \\ \cline{2-4}
\end{tblr}
\]
\end{minipage}  
\hfill
\begin{minipage}{0.3\textwidth} 
    \[
 Z: \ \begin{tblr}{c|c|c|c|}\cline{2-4}
  & x & y & w \\ \cline{2-4}
  & 1 & P_1 & 1 \\
  & c_1 & P_1 & c_1 \\
  & c_3 & P_1 & c_3 \\ \cline[dashed]{2-4}
  & 2 & N_2 & 2 \\
  & c_1 & N_2 & c_1 \\ \cline[dashed]{2-4}
   & 3 & P_3 & 1 \\
   & c_2 & P_3 & c_2 \\
    & c_3 & P_3 & c_3 \\ \cline{2-4}
\end{tblr} 
\]
\end{minipage}
\caption{The team $X$ and the partition $Y,Z$ resulting from the assignment $I$ ($y$-blocks are separated by dashed lines).}~\label{fig:dep(x,y) or_y^b dep(x,z)}
\end{figure}
\end{example}

The main interest in Lemma~\ref{lem:realizability-reduction} is that it does not rely on a specific team construction,  but, instead, relies  more on structural property that a team has to satisfy to interpret the $2$-\textsc{sat} problem.  The use of the graph representation makes it also possible to abstract from the specific variables name that appears, provided two different labels can be used (here $\bar x y$ and $\bar z w$) and that the chosen block variable (here $y$) allows for the necessary edges to appear.

\subsection{The final step of the classification}\label{subsec:final step}

We are now ready to derive the complexity results that will lead to the complexity classification described in Theorem~\ref{thm:class-general}. We start with  the single $\LOGSPACE$-complete case.

\begin{lemma} \label{lem:L-complete-general}
If $\varphi$ is the block disjunction
$\dep(x_1,\ldots,x_m,y) \vee^b_y \dep(x_1,\ldots,x_m,y)$,
then $\MC(\varphi)$ is $\LOGSPACE$-complete
\end{lemma}

%\begin{highlight} 
\begin{proof}
To prove membership in $\LOGSPACE$, let us suppose that $X$ is a team on domain $\{x_1,...,x_m,y\}$. Let $y$ be the  block variable and let $\bl(B)=\{\bl(b_1),...,\bl(b_n)\}$ be an enumeration of the $y$-blocks of $X$, where $b_1,...,b_n$ are the values for $y$ in $X$. Let $G=(B,E_{\bar xy})$ be the graph representing forbidden patterns for $\dep(\bar x,y)$ in $X$. Because all assignments in a block have the same value for $y$, the graph $G$ has no self-loop: two assignments belonging to the same block are hence compatible for $\dep(\bar x,y)$. Each edge $e=(b_i,b_j)$ between two block-vertices indicates that the assignments of the two blocks can not belong to the same sub-team of $Y$ satisfying  $\dep(\bar x,y)$. Hence, it is obvious that the following statements are equivalent:
\begin{enumerate}
\item $X\models \dep(\bar x,y)\vee^b_y \dep(\bar x,y)$;
\item $G$ has no cycle of odd length; 
\item $G$ is $2$-colorable.
\end{enumerate}
Constructing $G$ from $X$ can be done in $\LOGSPACE$, as is deciding {\sc $2$-Colorability}.

For the $\LOGSPACE$-hardness proof, we reduce {\sc $2$-Colorability}  to $\MC(\varphi)$ for $\varphi=\dep(\bar x,y)\vee^b_y \dep(\bar x,y)$. Let $G$ be a graph and let $X_G$ be the team on $\{\bar x,y\}$ such that $(\bar e,a)$ is in $X_G$ if the node $a$ of $G$ is incident to the edge $e$ of $G$.
We claim that the following hold.

(1)  If $G$ is not $2$-colorable, then $X_G \not \models  \dep(\bar x,y) \vee^b_y \dep(\bar x,y)$. Indeed, in that case 
$G$ contains an odd cycle with nodes, say, $a_1$, $a_2$, ..., $a_{2n+1}$ and edges $e_1=(a_1,a_2)$, $e_2=(a_2,a_3)$, ...,
$e_{2n+1}=(a_{2n+1},a_1)$. If $X_G\models \varphi$, then there exists $Y,Z\subseteq X$ such that $Y\models \dep(\bar x,y)$ and $Z\models \dep(\bar x,y)$. For each edge $e=(a,b)$ in the list, each of the two associated assignments $s_1=(\bar e,a)$ and $s_2=(\bar e,b)$ must belong to different sub-teams. W.l.o.g., setting $(\overline{e_1},a_1)\in Y$ and $(\tu{e_1},a_2)\in Z$ yields that $(\tu{e_2},a_2)\in Z$ because of the block condition on $y$, hence  $(\tu{e_2},a_3)\in Y$. It is not hard to see that this will force, by induction, $(\tu{e_{2n+1}},a_{2n+1})\in Y$ and  $(\tu{e_{2n+1}},a_{1})\in Z$, thus breaking the y-block condition for value $a_1$. Then,  the subteam of $X_G$ arising from these nodes and edges does not satisfy $\dep(\bar x,y) \vee^b_y \dep(\bar x,y)$, hence $X_G$ does not satisfy $\dep(\bar x,y) \vee^b_y \dep(\bar x,y)$ by downward closure.

(2)  Assume now that $G$ is $2$-colorable and let $c$ be a $2$-coloring with colors $A$ and $B$ of the nodes, i.e.,   $c(a) =A$ or $c(a) =B$ for each node and no two nodes connected via an edge receive the same color.  Let $Y = \{ (\bar e,a) \in X: c(a) = A \}$ and $Z =\{ (\bar e,a) \in X: c(a) = B \}$.  This partition witnesses that $X$ satisfies $\dep(\bar x,y) \vee^b_y \dep(\bar x,y)$
because for all  $s=(\bar e,a)$ and $s'=(\bar e,b)$, since $G$ is 2-colorable (hence, $a$ and $b$ have different colors) we must have that  one of them is in $Y$ and the other is in $Z$; furthermore, since each node has a unique color, we have that the block constraint is satisfied. 
\end{proof}
%\end{highlight}

We now turn to the $\NL$-hard cases.

\begin{lemma} \label{lem:NL-hard-cases}
Let $\varphi$ be a block disjunction of the form
$\dep(x_1,\ldots,x_m,y) \vee^b_y \dep(z_1,\ldots,z_n,w)$, where $m,n\geq 1$. Then $\MC(\varphi)$ is $\NL$-hard when   one of the following holds for the sets $\{x_1,\ldots,x_m\}$ and
$\{z_1,\ldots,z_n\}$ of independent occurrences and for the  variables $y$ and $w$:

   \begin{enumerate}
    %\item $\dep(x,y)\vee^b_y \dep(z,w)$
    \item $\{x_1,\ldots,x_m\}=\{z_1,\ldots,z_n\}$ and $y\neq w$ %(unary counterpart: $\dep(x,y)\vee^b_y \dep(x,w)$).
    \item $\{x_1,\ldots,x_m\} \subset \{z_1,\ldots,z_n\}$ and $y\neq w$  %(unary counterpart: $\dep(x,y)\vee^b_y \dep(x,w)$).
    \item $\{x_1,\ldots,x_m\} \subset \{z_1,\ldots,z_n\}$ and $y=w$ %(unary counterpart: $\dep(x,y)\vee^b_y \dep(z,y)$)
    \item $\{x_1,\ldots,x_m\} \supset \{z_1,\ldots,z_n\}$, $y\neq w$, and $w\not\in \{x_1,...,x_m\}$ %(unary counterpart: $\dep(x,y)\vee^b_y \dep(x,w)$).
    \item $\{x_1,\ldots,x_m\} \supset \{z_1,\ldots,z_n\}$, $y\neq w$, and $w\in \{x_1,...,x_m\}$
    \item $\{x_1,\ldots,x_m\} \not \subseteq \{z_1,\ldots,z_n\}$, $\{z_1,\ldots,z_n\} \not \subseteq \{x_1,\ldots,x_m\}$, $y\neq w$,  $w\not\in\{x_1,...,x_m\}\backslash \{z_1,...,z_n\}$ %(unary counterpart: $\dep(x,y)\vee^b_y \vee^b_y \dep(z,w)$)
    \item $\{x_1,\ldots,x_m\} \not \subseteq \{z_1,\ldots,z_n\}$,  $\{z_1,\ldots,z_n\} \not \subseteq \{x_1,\ldots,x_m\}$, $y\neq w$, $w\in\{x_1,...,x_m\}\backslash \{z_1,...,z_n\}$ 
    \item $\{x_1,\ldots,x_m\} \not \subseteq \{z_1,\ldots,z_n\}$,  $\{z_1,\ldots,z_n\} \not \subseteq \{x_1,\ldots,x_m\}$, and $y= w$ %(unary counterpart $\dep(x,y)\vee^b_y \dep(z,y)$)
   \end{enumerate}
\end{lemma}

\begin{proof} 
 We show that in each of the above cases  there is a logarithmic-space function $g$ such that if  $\theta$ is a $2$-\rm{CNF} formula, then $g(\theta)$ is a team $X$ that realizes the forbidden patterns structure $G$ for $\theta$. Then, $\NLOGSPACE$-hardness follows from Lemma~\ref{lem:realizability-reduction}. 

%\begin{enumerate}[wide, labelwidth=!, labelindent=0pt]
   
%\item %
\noindent (1)
\textbf{The case $\{x_1,\ldots,x_m\}=\{z_1,\ldots,z_n\}$ and $y\neq w$.} % $\dep(x,y)\vee^b_y \dep(x,w)$ (i.e. $x=z$). }

We will show the realizability of $G$. Let $\varphi=\dep(\bar x,y) \vee^b_y \dep(\bar x,w)$ be such a formula. The following team realizes the graph $G$.

\begin{enumerate}
    \item For every variable $p_j$,  create the assignments   $(\overline{j},  P_j, P_j)$  and $(\overline{j},  N_j ,N_j)$, where the positions are $(\bar x, y,w)$. Such pairs of assignments realize the forbidden variable gadget $G_j^v$. Indeed, these two assignments make blocks $P_j$ and $N_j$ incompatible for constraints $\dep(\bar x,y)$ and  $\dep(\bar x,w)$.
    \item For every clause $c_i$ that is the disjunction of the literals $(l_j \vee l_k)$, create the  assignments $(\overline{c_i}, L_j, c_i)$ and $(\overline{c_i},L_k,c_i)$, where again the positions are $(\bar x,y,w)$ and where $c_i$ is a fresh value. This makes block $L_k$ and $L_j$ incompatible for $\dep(\bar x,y)$ (but fully compatible for $\dep(\bar x,w)$). Again, using the new value $c_i$ prevent this configuration to interfere with some other generated by different clauses.
\end{enumerate}

\noindent (2)  \textbf{The case  $\{x_1,\ldots,x_m\} \subset \{z_1,\ldots,z_n\}$ and $y\neq w$.}

This case is clearly a generalization of the preceding one, so the $\NL$-hardness follows. For the sake of completeness, let us give a reduction from the preceding case. Let $\varphi=\dep(\bar x,y) \vee^b_y \dep(\bar x,w)$ as above and let $\varphi'=\dep(\bar x,y) \vee^b_y \dep(\bar x,\bar z', w)$, where $\bar z'=z_{m+1},...,z_n$ is non empty. Let $X$ be a team on the domain $\dom(X')=\{x_1,...,x_m,y,w\}$ and let $X'$ defined on $\dom(X')=\{x_1,...,x_m,\tu z',y,w\}$ be $X'=X[z_i=0, i=m+1,...,n]$. It is clear that $X\models \varphi$ if and only if $X'\models \varphi'$.

%\medskip

\noindent (3)  \textbf{The case $\{x_1,\ldots,x_m\} \subset \{z_1,\ldots,z_n\}$ and $y=w$} % $\dep(x,y)\vee^b_y \dep(z,y)$ (i.e. $w=y$). }
 
Let  $\varphi=\dep(\bar x,y) \vee^b_y \dep(\bar x, \bar{z}',y)$ with $\bar{z}'=z_{m+1},\ldots,z_n$ and $\tu z=\tu x,\tu z'$ be such a formula. The following team on the domain $\{\bar x,y,\bar z'\}$ realizes the graph $G$.

\begin{enumerate}
    \item For every variable $p_j$,  create the assignments   $(\overline{j},  P_j, \overline{j})$,  $(\overline{j},N_j, \overline{j})$,  where the positions are $(\bar x,y,\bar z')$.  These assignments make blocks $P_j$ and $N_j$ incompatible for constraints $\dep(\bar x,y)$ and $\dep(\bar z,y)=\dep(\bar x, \bar{z}',y)$.
    \item For every clause $c_i$ that is the disjunction of the literals $(l_j \vee l_k)$, create the  assignments $(\bar{c_i}, L_j, \bar 0)$ and $(\bar{c_i},L_k,\bar 1)$, where again the positions are  $(\bar x,y,\bar z')$. This makes block $L_k$ and $L_j$ incompatible for $\dep(\bar x,y)$, but compatible for $\dep(\bar z,y)$. 
\end{enumerate}

Using the value $j$ (proper to variable $j$) and $c_i$ (proper to clause $i$) prevents assignments for different variables or clauses to interfere with respect to  $\dep(\bar x,y)$ and $\dep(\bar z,y)$.

\noindent (4)  \textbf{The case $\{x_1,\ldots,x_m\} \supset \{z_1,\ldots,z_n\}$, $y\neq w$ and $w\not\in \{x_1,...,x_m\}$.}

Let  $\varphi=\dep(\bar z, \bar{x}', y) \vee^b_y \dep(\bar z,w)$ with $\bar{x}'=x_{n+1},\ldots,x_m$ and $\tu x=\tu z,\tu x'$ be such a formula. The following team on the domain $\{\bar z,\bar x',y,w\}$ realizes the graph $G$.

\begin{enumerate}
    \item For every variable $p_j$,  create the assignments   $(\bar j, \bar 0, P_j, P_j)$  and $(\bar j,\bar 0,  N_j, N_j)$, where the positions are $(\bar z,\bar x',y,w)$. Such a pair of assignments implements the variable gadget $G_j^v$. Indeed, these two assignments make blocks $P_j$ and $N_j$ incompatible for constraints $\dep(\bar x,y)=\dep(\bar z, \bar{x}', y)$ but also $\dep(\bar z,w)$.
    \item For every clause $c_i$ that is the disjunction of the literals $(l_j \vee l_k)$, create the  assignments $(\bar{c_i}, \bar 0, L_j, c_i)$ and $(\bar{c_i}, \bar 0, L_k, c_i)$, where again the positions are $(\bar z,\bar x',y,w)$ and where $c_i$ is a fresh value. This makes block $L_k$ and $L_j$ incompatible for $\dep(\tu x,y)$ (but fully compatible for $\dep(\tu z,w)$). Again, using the new value $c_i$ prevents this pair of assignments from interfering with some other generated by different clauses, hence it prevents from creating new unwanted edges in the forbidden pattern graph.
\end{enumerate}

\noindent (5)  \textbf{The case $\{x_1,\ldots,x_m\} \supset \{z_1,\ldots,z_n\}$, $y\neq w$, and $w\in \{x_1,...,x_m\}\backslash \{z_1,\ldots,z_n\}$}

Without loss of generality, suppose that $\{x_1,\ldots,x_n\}=\{z_1,\ldots,z_n\}$ and  $w=x_{n+1}$. Let  $\varphi=\dep(\bar z, x_{n+1}, \bar{x}', y) \vee^b_y \dep(\bar z,x_{n+1})$ with $\bar{x}'=x_{n+2},\ldots,x_m$ and $\tu x=\tu z,x_{n+1},\tu x'$ be such a formula. The following team on the domain $\{\bar z,x_{n+1},\bar x',y\}$ realizes the graph $G$.

\begin{enumerate}
    \item For every variable $p_j$,  create the assignments   $(\bar{0_j},0_j, \bar 0, P_j)$, $(\bar{0_j},0_j, \bar 0, N_j)$, $(\bar{1_j},0, \bar 0, P_j)$ and $(\bar{1_j},1, \bar 0, N_j)$ where the positions are $(\bar z,x_{n+1},\bar x',y)$. Such pair of assignments implement the variable gadget $G_j^v$ to be implemented. Indeed, these two assignments make blocks $P_j$ and $N_j$ incompatible for constraints $\dep(\bar x,y)=\dep(\bar z, x_{n+1}, \bar{x}', y)$ but also $\dep(\bar z,x_{n+1})$.
    \item For every clause $c_i$ that is the disjunction of the literals $(l_j \vee l_k)$, create the  assignments $(\bar{c_i},0, \bar{c_i}, L_j)$ and $(\bar{c_i},0, \bar{c_i}, L_k)$, where again the positions are $(\bar z,x_{n+1},\bar x',y)$ and where $c_i$ is a fresh value. This makes block $L_k$ and $L_j$ incompatible for $\dep(\tu x,y)$ (but fully compatible for $\dep(\tu z,x_{n+1})$). Again, using the new value $c_i$ prevent this pair of assignments to interfere with some other generated by different clauses hence to create new unwanted edge in the forbidden pattern graph.
\end{enumerate}

%\medskip
\noindent (6)  \textbf{The case $\{x_1,\ldots,x_m\} \not \subseteq \{z_1,\ldots,z_n\}$,  $\{z_1,\ldots,z_n\} \not \subseteq \{x_1,\ldots,x_m\}$, $y\neq w$, and $w\not\in\{x_1,...,x_m\}$}%\backslash \{z_1,...,z_n\}$}  %$\dep(x,y)\vee^b_y \dep(z,w)$. }

Let $\bar t=t_1,\ldots,t_h$ where $\{t_1,...,t_h\}=\{x_1,\ldots,x_m\} \cap \{z_1,\ldots,z_n\}$ and let 
  $\bar x=\bar t,\bar x'$ and $\bar z=\bar t,\bar z'$ and let $\varphi=\dep(\bar t,\bar x',y) \vee^b_y \dep(\bar t,\bar z',w)$.

\begin{enumerate}
    \item For every variable $p_j$,  create the assignments   $(\bar 0, \bar{0_j},   \bar{0_j}, P_j, P_j)$  and $(\bar 0,\bar{0_j},  \bar{0_j}, N_j, N_j)$, where the positions are $(\bar t,\bar x',\bar z',y,w)$. Such pair of assignments allows for the forbidden variable gadget $G_j^v$ to be implemented. Indeed, these two assignments make blocks $P_j$ and $N_j$ incompatible for constraints $\dep(\bar x,y)=\dep(\bar t,\bar x',y)$, but also for $\dep(\bar z,w)=\dep(\bar t,\bar z',w)$.
    \item For every clause $c_i$ that is the disjunction of the literals $(l_j \vee l_k)$, create the  assignments $(\bar 0, \bar{c_i},  \bar{c_i}, L_j, c_i)$ and $(\bar 0, \bar{c_i},  \bar{c_i}, L_k, c_i)$, where again the positions are $(\bar t, \bar x',\bar z',y,w)$ and where $c_i$ is a fresh value. This makes block $L_k$ and $L_j$ incompatible for $\dep(\tu x,y)$ (but fully compatible for $\dep(\tu z,w)$). %Using the new value $c_i$ prevent this pair of assignments to interfere with some other generated by different clauses hence to create new unwanted edge in the forbidden pattern graph.
\end{enumerate}

\noindent (7)  \textbf{The case $\{x_1,\ldots,x_m\} \not \subseteq \{z_1,\ldots,z_n\}$, $\{z_1,\ldots,z_n\} \not \subseteq \{x_1,\ldots,x_m\}$, $y\neq w$, and\\ $w\in\{x_1,...,x_m\}\backslash \{z_1,...,z_n\}$}  %$\dep(x,y)\vee^b_y \dep(z,w)$. }

Let $\bar t=t_1,\ldots,t_h$ where $\{t_1,...,t_h\}=\{x_1,\ldots,x_m\} \cap \{z_1,\ldots,z_n\}$. Suppose $x_1\not\in\{t_1,...,t_h\}$ and $w=x_1$. Let 
  $\bar x=\bar t,x_1,\bar x'$ and $\bar z=\bar t,\bar z'$. Note that $\bar x'$ and $\bar z'$ are non empty. Let $\varphi=\dep(\bar t,x_1,\bar x',y) \vee^b_y \dep(\bar t,\bar z',x_1)$.
%\medskip

\begin{enumerate}
    \item For every variable $p_j$,  create the assignments  
    
    $(\bar{0_j}, 0_j, \bar{0_j},\bar{0_j}, P_j)$, $(\bar{0_j}, 0_j, \bar{0_j},\bar{0_j}, N_j)$,  $(\bar{1_j}, 0,\bar{0_j}, \bar{0_j},P_j)$, $(\bar{1_j}, 1,\bar{0_j}, \bar{0_j},N_j)$, where the positions are $(\bar t,x_1,\bar x',\bar z',y)$.  These four assignments make blocks $P_j$ and $N_j$ incompatible for constraints $\dep(\tu x,y)=\dep(\bar t,x_1,\bar x',y)$ and $\dep(\tu z,w)=\dep(\bar t,\bar z',x_1)$.
    \item For every clause $c_i$ that is the disjunction of the literals $(l_j \vee l_k)$, create the  assignments $(\bar{0},0,\bar{c_i},\bar{c_i}, L_j)$ and $(\bar{0},0,\bar{c_i},\bar{c_i}, L_k)$, where again the positions are  $(\bar t,x_1,\bar x',\bar z',y)$. This makes block $L_k$ and $L_j$ incompatible for $\dep(\bar x,y)$ (but fully compatible for $\dep(\bar z,w)$). 
\end{enumerate}

\noindent (8) \textbf{The case $\{x_1,\ldots,x_m\} \not \subseteq \{z_1,\ldots,z_n\}$,  $\{z_1,\ldots,z_n\} \not \subseteq \{x_1,\ldots,x_m\}$,  and $y= w$.} %$\dep(x,y)\vee^b_y \dep(z,x)$ (i.e. $w=x$). }

Let $\bar t=t_1,\ldots,t_h$ where $\{t_1,...,t_h\}=\{x_1,\ldots,x_m\} \cap \{z_1,\ldots,z_n\}$ and let 
  $\bar x=\bar t,\bar x'$ and $\bar z=\bar t,\bar z'$ and let $\varphi=\dep(\bar t,\bar x',y) \vee^b_y \dep(\bar t,\bar z',y)$.

(a) For every variable $p_j$,  create the assignments   $(\bar 0, \bar{0_j}, \bar{0_j},P_j)$, $(\bar 0, \bar{0_j}, \bar{0_j},  N_j)$
    %,  $(\bar 0, \bar{0_j}, \bar{1_j},N_j)$ and $(\bar 0,1_j, 1_j,N_j)$ 
    where the positions are $(\bar t,\bar x',\bar z',y)$.  These four assignments make blocks $P_j$ and $N_j$ incompatible for constraints $\dep(\bar x,y)=\dep(\bar t,\bar x',y)$ and $\dep(\bar z,w)=\dep(\bar t,\bar z',y)$.
    
(b)  For every clause $c_i$ that is the disjunction of the literals $(l_j \vee l_k)$, create the  assignments $(\bar{0},\bar{c_i},\bar{1_i}, L_j)$ and $(\bar{0},\bar{c_i},\bar{2_i},L_k)$, where again the positions are  $(\bar t,\bar x',\bar z',y)$. This makes block $L_k$ and $L_j$ incompatible for $\dep(\bar x,y)$ (but fully compatible for $\dep(\bar z,w)$). Using the new values $c_i,1_i,2_i$ prevents this configuration from interfering with   configurations generated by different clauses.
\end{proof}

\section{Block disjunction of a functional  dependency and an  anti-functional dependency}~\label{sec:afunctional dependency}

\emph{Anti-functional dependencies} were considered in the early days of relational databases and were denoted by 
$\tu x \mynotimplies y$
(see 
\cite{DBLP:journals/ipl/BraP83,DeBraThesis87}). 
In dependence logic, anti-functional dependencies are called \emph{anonymity atoms} and are denoted here by
$\adep(\tu x,y)$. By definition, a team $X$ satisfies an anonymity atom $\adep(\tu x,y)$, denoted $X\models \adep(\tu x,y)$, if for 
for every assignment $s\in X$, there exists an assignment $s' \in X$ such that $s'(\tu x)=s(\tu x)$ and
$s'( y)\ne s( y)$. 
%As defined in \cite{DBLP:journals/ipl/BraP83,DeBraThesis87},
%an \emph{anti-functional dependency} is an expression of the form  $\tu x \ \Upsilon \ y$. In dependence logic, anti-functional dependencies are called \emph{anonymity atoms} and are denoted by
%$\adep(\tu x,y)$. By definition, a team $X$ satisfies an anonymity atom $\adep(\tu x,y)$, denoted $X\models \adep(\tu x,y)$ if for 
%for every assignment $s\in X$, there exists an assignment $s' \in X$ such that $s'(\tu x)=s(\tu x)$ and
%$s'( y)\ne s( y)$. 
%
%\item  $\adep(\tu x,\tu y)$ %and $\tu x \mid \tu %y$ are 
%is an \emph{anonymity atom}, with the semantic rule %and \emph{exclusion} atoms, respectively, with the semantic rules
%\begin{description}
%\item $X \models \tu x\ \Upsilon\ \tu y$ iff for all $s\in X$ there exists an $s' \in X$ such that $s'(\tu x)=s(\tu x)$ and
%$s'(\tu y)\ne s(\tu y)$. 
%\end{description}
%\item the semantic of disjunction is given by:
%\begin{description}
%    \item[]  $X \models \psi \vee \theta$ iff  there are $Y$ and $Z$ such that $Y \cup Z=X$,  $Y \models \psi$ and $Z \models \theta$. 
%\end{description}
%\end{itemize}
%
%\begin{example}~\label{example: horizontal decomposition}
%
A \emph{horizontal decomposition} of a relation $R$ is a  splitting of $R$ into two parts $R_1$ 
and $R_2$, so that $R_1$ satisfies a given functional dependency $\tu x \rightarrow y$, while  the $R_2$ satisfies the anonymity atom $\adep(\tu x, y)$. Furthermore,  it is stipulated that no two tuples $t_1\in R_1$ and $t_2\in R_2$ can agree on $\tu x$  (see the notion of  an $X$-complete set in~\cite{DeBraThesis87,DBLP:journals/ipl/BraP83}). In team semantics, such a decomposition  is expressed by the formula
$
\dep(\tu x,y) \vee^b_x \adep(\tu x,y)
$.

In \cite{DurandK12}, 
the following result was proved about the complexity of the model-checking problem for the extension of $\FO$ with anonymity atoms. 

\begin{proposition} \label{prop:PTIME} \emph{\cite{DurandK12}}
Let $\varphi$ be a  formula built using the following context-free grammar~\footnote{Actually, the result remains true by also allowing inclusion atoms $\tu x \subseteq \tu y$ and constancy atom $\dep(x)$}
        \[\varphi:=\alpha \ |\  \adep(\tu x,\tu y) \  |\  \varphi\vee\varphi \ |\  \varphi\vee^b_x\varphi \ |\  \varphi\wedge\varphi \ |\  \exists x\varphi \ |\  \forall x\varphi,
\]
where $\alpha$ is a $\FO$-formula.  Then, $\MC(\varphi)\in \Ptime$.
\end{proposition}
 The proof of Proposition \ref{prop:PTIME} entails a translation to the satisfiability problem of a dual Horn formula (i.e.,  a  propositional formula in CNF whose clauses contain at most one negative literal). Note that the complexity is not known if strict block disjunctions are also allowed.

%Some results  concerning the model-checking problem for disjunctions of a dependence atom and an anonymity atom are known or are easy to prove.

%\arnaud{We once talked about putting first (2) and (3) and just cite ~\cite{DurandKV24} for (1) but out of the proposition (to contextualize the complexity of the FO for adep only. What would you think about doing that?}

Our next result concerns
the complexity of the model-checking problem for formulas that are block disjunctions of an anonymity atom and one or two dependence atoms.

\begin{proposition} The following statements are true.
\begin{enumerate}
   
     \item If $\varphi$ is of the form $\psi \vee_t^b \adep(\tu z,\tu w)$,  where $\psi$ is a block disjunction of two dependence atoms, then $\MC(\varphi)\in \NL$.
        %Let $\varphi=\dep(\tu x,y) \vee_t \adep(\tu z,\tu w)$ then, $\MC(\varphi)\in \Ptime$. 
        The result holds also for the strict block disjunction $\vee_t$.  
        %The same bound holds for strict block disjunction $\vee_x$. 

        \item If  $\varphi$ is of the form $\dep(\tu x,y) \vee_t \adep(\tu z,\tu w)$,  then $\MC(\varphi)\in \FO$.

  \end{enumerate}
\end{proposition}

\begin{proof}
    %Both results are proved in a more general form in~\cite{DurandKV24}. 
   
    The first item is a refinement of a result in~\cite{DurandKV24} (there, a bigger fragment is shown to be in $\Ptime$). Here, we prove membership in $\NLOGSPACE$ by composing  two deterministic logarithmic-space processes followed by a non-deterministic logarithmic space one. Let $X$ be a team.
    We first compute $X'$,  the maximal subteam of $X$ satisfying $\adep(\tu z,\tu w)$. Computing $X'$ is in $\FO$ since it is the set of $s$ such that there exists $s'\in X$ such that $s(\tu z)=s'(\tu z)$ and  $s(\tu w)\neq s'(\tu w)$.  As a second step, we compute $X''\subset X'$, the maximal subteam of $X'$ that forms a $t$-block. To do this, for every $s\in X'$, we run through all $s'\in X$ such that $s(t)=s'(t)$ and put $s$ in $X''$ if all such $s'$ are already in $X'$. Hence $X''\in \FO$ since it is the set of $s$ such that
    \[
    X'(s) \wedge \forall s' \big ((X(s') \wedge s(t)=s'(t)) \rightarrow X'(s')\big ).
    \]
    %This is again in logarithmic space given $X$ and $X'$ as input. 
    Finally, observe that  $X\models \varphi$ if and only if  there exists $X'''\supseteq X\backslash X''$ such that $X'''$ is a $t$-block and $X'''\models \psi$. 
    Since $\psi$ is downward closed, there exists $X'''\supseteq X\backslash X''$  such that $X'''\models \psi$ if and only if and only if $X\backslash X''\models \psi$. Since  $X''$ is a $t$-block, so is $X\backslash X''$. Thus,  we only need to compute $X\backslash X''$ and check whether it satisfies $\psi$. Since the latter task is in $\NL$,  the proof of the second item
    is complete.
    %of the second item.

    The proof of the second item is similar: it suffices to check that  $X\backslash X''\models \dep(\tu x,y)$.\end{proof}

%The preceding proposition shows that  adding an anonymity atom as a disjunct to a disjunction of two dependence atoms does not fundamentally change the complexity of the model-checking. 

%\textcolor{blue}{A: The proof above seems to imply that if there is only one dependence atom i.e. in the case of $\varphi=\dep(\tu x,y) \vee_t \adep(\tu z,\tu w)$ (a generalization of the formula used to specify the first step of the horizontal decomposition) then the model checking is  $\logspace$-complete. }

\section{Synopsis and Outlook}

In this paper, we classified the computational complexity of the model-checking problem for block disjunctions of two dependence atoms by establishing a trichotomy result along the lines of $\NLOGSPACE$-completeness, $\LOGSPACE$-completeness, and first-order definability. 
The work reported here suggests several directions for future investigation, including the following:

(1)~ Can we classify the complexity of the model-checking problem for three or  more block disjunctions of dependence atoms?  It is not hard to see that there are block disjunctions of three dependence atoms whose model-checking problem in NP-complete. Thus, a classification result may take the form of  a trichotomy theorem along the lines of $\mathsf{NP}$-completeness, polynomial-time solvability, and $\FO$-definability, but the boundary of such a dichotomy is unclear at present.

 (2)~ Can we classify the complexity of the model-checking problem for block disjunctions of dependence atoms in which the block condition is imposed on several variables, instead of just one?
A preliminary investigation suggests that, although the general case stays in $\NLOGSPACE$, serious combinatorial challenges arise when the blocks consist of multiple variables.

(3)~ Analyze the implication problem for functional dependencies and block disjunctions of dependence atoms. In particular, is there a sound and complete axiomatization for reasoning about these dependencies?

(4)~ There is an extensive body of work on the discovery of functional dependencies (e.g., see
\cite{DBLP:journals/pvldb/PapenbrockEMNRZ15} for an experimental comparison of several different algorithms for functional-dependency discovery and see also \cite[Chapter 2]{DBLP:books/acm/IlyasC19} for the role of functional-dependency discovery in data cleaning). It would be interesting to design algorithms for the discovery of block disjunctions of dependence atoms and then use them to discover such dependencies in real-life data sets.

%%%% Comment Armstrong relation
\commentout{
\section{Armstrong Relations} \label{sec:armstrong}

In this section, we collect some observations about Armstrong relations in the team-semantics setting.

\begin{definition} \label{defn:armstrong}
Let $\tilde{R}$ be a relation symbol with attributes $A_1,\ldots,A_n$  and let $\mathcal C$ be a set of constraints (dependencies) on $\tilde{R}$. 
\begin{itemize}
\item Let $\Sigma$ be a subset of $\mathcal C$ and let $\psi$ be a constraint in $\mathcal C$. Then
$\Sigma\models \psi$ means that $\psi$ is true on every finite $\tilde{R}$-relation $R$ that  satisfies every constraint in $\Sigma$.
\item Let $\Sigma$ be a subset of $\mathcal C$ and let $R$ be a (not necessarily finite) $\tilde{R}$-relation. We say that
$R$ is an \emph{Armstrong relation for $\Sigma$ with respect to $\mathcal C$} if for every $\psi\in \mathcal C$, we have that $\Sigma\models \psi$ if and only if $R$ satisfies $\psi$.
\end{itemize}
\end{definition}

In \cite{DBLP:conf/sigmod/BeeriFH77,fagin-armstrong}, disjoint unions were used to show that Armstrong relations exist for sets of functional dependencies and sets of multi-valued dependencies.  We will state and prove a more general result that will be of interest to us in the sequel. We begin with a definition.

\begin{definition} \label{defn-strongly-closed} Let $\tilde{R}$ be a relation symbol with attributes $A_1,\ldots,A_n$  and let $\psi$ be a constraint on $\tilde{R}$. 
\begin{itemize}
\item 
We say that $\psi$ is \emph{closed under disjoint unions} if for every sequence (finite or infinite) $R_1,\ldots,R_k, \ldots$ of $\tilde{R}$-relations each of which satisfies $\psi$, we have that 
the disjoint union $\bigoplus_{k\geq 1}R_k$ also satisfies $\psi$.
\item We say that $\psi$ is \emph{strongly closed under disjoint unions} if for every sequence (finite or infinite) $R_1,\ldots,R_k, \ldots$ of $\tilde{R}$-relations, we have that the following statements are equivalent:
\begin{enumerate}
\item $R_k\models \psi$, for every relation $R_k$ in the sequence.
\item $\bigoplus_{k\geq 1}R_k \models \psi$.
\end{enumerate}

\end{itemize}
\end{definition}

\begin{proposition}\label{prop:armst-disj-union} Let $\tilde{R}$ be a relation symbol with attributes $A_1,\ldots,A_n$  and let $\mathcal C$ be a set of constraints  on $\tilde{R}$ such that every constraint in $\mathcal C$ is strongly closed under disjoint unions. Then the following statements are true:
\begin{enumerate}
\item Every subset $\Sigma$ of $\mathcal C$ has an Armstrong relation.
\item If $\mathcal C$ is finite, then every subset $\Sigma$ of $\mathcal C$ has a finite Armstrong relation.
\end{enumerate}
\end{proposition}

\begin{proof}
Let $\Sigma$ be a subset of $\mathcal C$
and let $\psi_1,\ldots, \psi_k, \ldots$ be a listing of all members $\psi$ of $\mathcal C$ such that $\Sigma \not \models \psi$. Then, by definition, there is a sequence $R_1,\ldots,R_k, \ldots$ of finite
$\tilde{R}$-relations such that $R_k\models \Sigma$ and $R_k\not \models \psi_k$ holds for every $k$.  We claim that  the disjoint union
$\bigoplus_{k\geq 1} R_k$ of these relations is an Armstrong relation for $\Sigma$.  To see this, assume first that 
$\psi$ is a constraint in $\mathcal C$ such that 
$\Sigma \models \psi$. Since $R_k\models \Sigma$ for every $k$, we have that
$R_k\models \psi$ holds for every $k$. Since $\psi$ is closed under disjoint unions, it follows that $\bigoplus_{k\geq 1}R_k\models \psi$. In the other direction, assume that $\psi$ is a constraint in $\mathcal C$ such that $\bigoplus_{k\geq 1} R_k \models \psi$. Since $\psi$ is strongly closed under disjoint unions, it follows that $R_k\models \psi$, for every $k$. In turn, this implies that $\Sigma\models \psi$, since otherwise $\psi$ would be one of the constraints  $\psi_j$ in the list $\psi_1,\ldots,\psi_k, \ldots$, hence we would have that $R_j\not \models \psi$.

If $\mathcal C$ is a finite set, then the list $R_1,\ldots,R_k, \ldots$ is finite, hence the disjoint union
$\bigoplus_{k\geq 1}R_k$ is finite. Thus, by what was proved above, $\Sigma$ has a finite Armstrong relation.
\end{proof}

The next result identifies several different types of constraints that are strongly closed  under disjoint unions.

\begin{proposition} \label{prop:dis-union}
Let $\tilde{R}$ be a relation symbol with attributes $A_1,\ldots,A_n$ 
and let $\psi$ be a formula over $\tilde{R}$ of one of the following types: 
\begin{enumerate}
\item A dependence atom
$\dep(\overline{x},y)$, where $\overline{x}$ is a non-empty tuple of variables (i.e., $\dep(\overline{x},y)$ is not a constancy atom); 
\item A disjunction $\dep(\overline{x},y) \vee \dep(\overline{z},w)$ of two dependence atoms $\dep(\overline{x},y)$ and $\dep(\overline{z},w)$, neither of which is a constancy atom; 
\item 
A block disjunction 
$\dep(\overline{x},y) \vee^b_t \dep(\overline{z},w)$ of two dependence atoms $\dep(\overline{x},y)$ and $\dep(\overline{z},w)$, neither of which is a constancy atom;
\item An afunctional dependency $\adep(\overline{x},y)$, where   $\overline{x}$ is a non-empty tuple of variables. 
\end{enumerate}
Then $\psi$ is strongly closed under disjoint unions.

%If $R_1,\ldots,R_k, \ldots $ is a (finite or infinite) sequence of $\tilde{R}$-relations, then the following statements are equivalent:
%\begin{enumerate}

%\item $R_k\models \psi$, for every relation $R_k$ in the sequence.
%\item $\bigoplus_{k\geq 1}R_k \models \psi$, where
%$\bigoplus_{k\geq 1}R_k$ is the disjoint union of the relations in the sequence.
%\end{enumerate}
\end{proposition}

\begin{proof}
We distinguish four cases, according to the type of the formula $\psi$.  We assume that the active domains of the relations $R_1,\ldots,R_k,\ldots$ are pairwise disjoint (else, we take disjoint copies of them).

%\smallskip

\noindent{\bf Case 1:} Let $\psi$ be a dependence atom
$\dep(\overline{x},y)$, where $\overline{x}$ is a non-empty tuple of variables. In this case, the result is known and a proof can be found in \cite{fagin-armstrong}. For completeness, we give the proof here. Assume first that
$R_k\models \dep(\overline{x},y)$ holds, for every relation $R_k$ in the sequence. We have to show that $\bigoplus R_{k\geq 1}\models \dep(\overline{x},y)$. Let $s$ and $s'$ be two tuples in 
$\bigoplus R_{k\geq 1}$ such that
$s[\overline{x}]=\overline{a}=s'[\overline{x}]$, $s[y]=b$, and $s'[y]=b'$.
 Since the active domains of the relations in $R_k$ are pairwise disjoint, there must exist some $j$ so that the $s\in R_j$ and $s'\in R_j$. Since $R_j\models \dep({\overline x},y)$, it follows that $b=b'$; thus,  $\bigoplus R_{k\geq 1}\models \dep(\overline{x},y)$. In the other direction, it is obvious that if
$\bigoplus_{k\geq 1}R_k \models \psi$, then  $R_k\models \psi$ holds for every relation $R_k$.

Note that if the tuple $\overline{x}$ were empty (i.e., if $\dep(\overline{x},y)$ is a constancy atom $\dep(y)$), then it not true that if $R_k\models \dep(y)$ holds for every relation $R_k$, then $\bigoplus_{k\geq 1}R_k \models \dep(y)$. The reason is that two of the relations, say $R_1$ and $R_2$, could have different constant values for $y$, hence their disjoint union does not satisfy $\dep(y)$.

%\smallskip

\noindent{\bf Case 2.} Let $\psi$ be a  disjunction $\dep(\overline{x},y) \vee \dep(\overline{z},w)$ of two dependence atoms $\dep(\overline{x},y)$ and $\dep(\overline{z},w)$, neither of which is a constancy atom. Assume first that
$R_k\models \psi$ holds for every relation $R_k$ in the sequence. Then, for every $k$,  there are relations $X_k$ and $Y_k$ such that
$R_k=X_k\cup Y_k$, $X_k\models \dep(\overline{x},y)$, and $Y_k\models
\dep(\overline{z},w)$. By the result established in Case 1, we have that
$\bigoplus_{k\geq 1}X_k \models \dep(\overline{x},y)$ and $\bigoplus_{k\geq 1}Y_k\models \dep(\overline{z},w)$. Moreover, $\bigoplus_{k\geq 1} R_k = (\bigoplus_{k\geq 1}X_k) \cup (\bigoplus_{k\geq 1} Y_k)$. Thus, $\bigoplus _{k\geq 1}R_k \models \dep(\overline{x},y) \vee \dep(\overline{z},w)$. In the other direction, assume that  $\bigoplus _{k\geq 1}R_k \models \dep(\overline{x},y) \vee \dep(\overline{z},w)$. Then there are two relations $X$ and $Y$ such that 
$\bigoplus_{k\geq 1} R_k = X\cup Y$,
$X\models \dep(\overline{x},y)$ and $Y\models \dep(\overline{z},w)$. For every $k$, let $X_k=X \cap R_k$ and $Y_k = Y\cap R_k$. Then, for every $k$, we have that
$R_k = X_k\cup Y_k$, $X_k \models \dep(\overline{x},y)$, and $Y_k \models \dep(\overline{z},w)$. Thus, $R_k \models  \dep(\overline{x},y) \vee \dep(\overline{z},w)$ holds for every $k$.

%\smallskip

\noindent{\bf Case 3:}  Let $\psi$ be a  block disjunction $\dep(\overline{x},y) \vee^b_t \dep(\overline{z},w)$ of two dependence atoms $\dep(\overline{x},y)$ and $\dep(\overline{z},w)$, neither of which is a constancy atom. The proof proceeds along the lines of the proof for Case 2, together with the observation that if $Y$ and $Z$ are $t$-blocks, then so are $Y_k$ and $Z_k$ for every $k$, and vice versa. 

%\smallskip

\noindent{\bf Case 4.} Let $\psi$ be an afunctional dependency $\adep(\overline{x},y)$, where $\overline{x}$ is a non-empty tuple of variables. Assume first that
$R_k\models \psi$ holds for every relation $R_k$ in the sequence. Then, for every relation $R_k$ and for every tuple $s$ in $R_k$, there is a tuple $s'\in R_k$ such that $s[\overline{x}]=s'[\overline{x}]$ and
$s[y]\not = s'[y]$. Therefore, the same holds true for $\bigoplus_{k\geq 1}R_k$, i.e., $\bigoplus_{k\geq 1}R_k \models \adep(\overline{x},y)$. In the other direction, assume that $\bigoplus_{k\geq 1}R_k \models \adep(\overline{x},y)$ holds. Take a relation $R_j$ for some $j$ and a tuple $s\in R_j$. Since $s\in \bigoplus_{k\geq 1}R_k$ and  $\bigoplus_{k\geq 1}R_k \models \adep(\overline{x},y)$, there is a tuple $s'\in \bigoplus_{k\geq 1}R_k$ such that
$s[\overline{x}]=s'[\overline{x}]$ and
$s[y]\not = s'[y]$. Since the active domains of the relations $R_k$ are pairwise disjoint, we must have that $s'\in R_j$, hence $R_j\models \adep(\overline{x},y)$.
\end{proof}

As an immediate consequence of Propositions \ref{prop:armst-disj-union} and \ref{prop:dis-union}, we obtain the following result.

\begin{corollary} \label{cor:armstrong}
 Let $\tilde{R}$ be a relation symbol with attributes $A_1,\ldots,A_n$ 
and let $\Sigma$ be
a set of functional dependencies, disjunctions of two dependence atoms none of which is a constancy atom, block disjunctions of two dependence atoms none of which is a constancy atom, and afunctional dependencies. Then $\Sigma$ has a finite Armstrong relation.

\end{corollary}

{\color{blue}{Additional comments and things to pursue:
\begin{itemize}
\item We do not need to restrict to disjunctions of two dependence atoms. We can allow allow any number of disjuncts, but then the number of such formulas is infinite, so the Armstrong relation is infinite. It becomes finite if we bound the number of disjuncts to a fixed value.
\item Armstrong relations in the presence of constancy atoms. Fagin \cite{fagin-armstrong} states that there is a ``patch'' for the disjoint unions construction - we need to study it.
\item Alternative constructions of Armstrong relations: we need to understand if disjunctions of two dependence atoms are closed under direct products (I doubt it).

{\bf Answer:} Disjunctions of dependence atoms need not be closed under disjunctions.

Consider the disjunction $\dep(x,y) \vee dep(x,y)$ and let
$R$  be the relation (team)
$$
\begin{array}{|c|c|}\hline
  x & y \\ \hline
 a & b  \\ \hline
a & c  \\ \hline
\end{array}
$$
where $b\not = c$.
Clearly, $R\models \dep(x,y) \vee \dep(x,y)$.
Consider now the direct product $R\times R$, which is the relation (team)

$$
\begin{array}{|c|c|}\hline
  x & y \\ \hline
 (a,a) & (b,b)  \\ \hline
(a,a) & (b,c)  \\ \hline
(a,a) & (c,b) \\ \hline
(a,a) & (c,c) \\ \hline
\end{array}
$$
Clearly $R\times R \not \models \dep(x,y) \vee \dep(x,y)$.

\item Upper and lower bounds on the size of Armstrong relations (they are exponentially large, in general).

\item Extensions from a single relation to a relational schema with multiple relation symbols.

\end{itemize}
}}
%%%%%%%%%
\newpage
} % end comment of Armstrong relation

%%%%%%%%%%%%%%%%%%%%%%%%%%%%%%%%%%%%%
%%%%%%%%%%%%%%%%%%%%%%%%%%%%%%%%%%%%%
%%% Comment old part on constancy atoms
\commentout{

\section{The case of constancy atoms (bis)}

Next, we consider the case in which at least one of the dependence atoms is a constancy atom.  Thus, we have to consider the block versions of the following five  disjunctions of two  atoms:
\begin{itemize}
\item $\dep(x) \vee \dep(y)$
\item $\dep(x) \vee \dep(x)$
\item $\dep(x) \vee \dep(y,z)$
\item $\dep(x) \vee \dep(x,z)$
\item $\dep(x) \vee \dep(y,x)$.
\end{itemize}

As shown in \cite{FKM-CSL-2026}, if $\varphi$ is one of the above formulas, then $\MC(\varphi)$ is in $\FO$. It what follows, we will show that the same holds true for the block versions of all these formulas. We begin by examining the case in which the block is on the variable $x$. In what follows, we identify an expression of the form $\dep(y,y)$
with the constancy atom
$\dep(y)$.

\begin{lemma} \label{lem:x-block-constancy}
Let $\dep(x)\vee \dep(y,z)$ be a disjunction in which the variables
$y,z$ may be equal to $x$ or to each other (thus,  $\dep(y,z))$ could be one of the  constancy atoms $\dep(x)$ and $\dep(y)$). Then 
$\MC(\dep(x)\vee^b_x \dep(y,z))$ is 
equivalent to $\MC(\dep(x)\vee  \dep(y,z))$.
Consequently, $\MC(\dep(x)\vee^b_x \dep(y,z))$  is in $\FO$.
%and, in fact, it is 
%definable by a universal $\FO$-formula.
\end{lemma}
\begin{proof}
Let $X$ be a team with domain $\{x,y,z\}$. We will show that the following statements are equivalent:
\begin{enumerate}
    \item[(1)] 
    $X\models \dep(x)\vee^b_x \dep(y,z)$.
   
    \item[(2)] $X\models \dep(x)\vee \dep(y,z)$; 
\end{enumerate}
The direction $(1) \Longrightarrow (2)$ is obvious, so we focus on the direction $(2) \Longrightarrow (1)$. 

Assume that $X\models \dep(x) \vee \dep(y,z)$. Then there are two subteams $Y$ and $Z$ of $X$ such that $X=Y\cup Z$, $Y\models \dep(x)$ and $Z\models \dep(y,z)$. Since $Y\models \dep(x)$, we have that there is a constant value $a$ such that all the entries in the $x$-column of $Y$ are equal to $a$. 
If $x\not = y$ and $x\not = z$, then the subteams $Y$ and $Z$ witness also the fact
that $X\models \dep(x)\vee^b_x \dep(y,z)$. 
So, assume that $x=y$ (the case in which  $x=z$ is similar).  If $Z$ contains  assignments $s$ such that $s(x)=a$, then move all such assignments to $Y$. Let $Y'$ and $Z'$ be the resulting teams. Then $Y'$ is a $x$-block, $Y'\models \dep(x)$, and $Z'\models \dep(y,z)$ by downward closure. Thus, $Y'$ and $Z'$ witness the fact that $X\models \dep(x)\vee^b_x \dep(y,z)$. 
\end{proof}
Next, we turn attention on the cases in which the block is on the variable $y$ or on the variable $z$.  Thus, we have to consider the following five block disjunctions:

\begin{itemize}
\item $\dep(x) \vee^b_y \dep(y)$
\item $\dep(x) \vee^b_y  \dep(y,z)$
\item $\dep(x) \vee^b_z  \dep(y,z)$
\item $\dep(x) \vee^b_z \dep(x,z)$
\item $\dep(x) \vee^b_y \dep(y,x)$.
\end{itemize}
From Lemma \ref{lem:FO-suff-gen} and the commutativity of disjunction, it follows
that if $\varphi$ is one of the formulas $\dep(x) \vee^b_y \dep(y)$, $\dep(x) \vee^b_y  \dep(y,z)$,  $\dep(x) \vee^b_y \dep(y,x)$, then
$\MC(\varphi)$ is in $\FO$.
({\color{red}{Actually, for the first one, we need to extend Lemma 1 to the case in which one of the  disjuncts is a constancy atom}}). So, it remains to consider the model-checking problem for the formulas 
$\dep(x) \vee^b_z  \dep(y,z)$
and  $\dep(x) \vee^b_z \dep(x,z)$.

\begin{lemma}\label{lem:FO-constancy-2}
 $\MC(\dep(x) \vee^b_z \dep(y,z))$ is in $\FO$.
\end{lemma}

\begin{proof}
If a team $X$ satisfies  $\dep(x) \vee^b_z \dep(y,z)$ then it must also satisfy $\dep(x) \vee \dep(y,z)$. For this, it is equivalent to state that there exists a value $a\in A$ such that every pairs of assignments $s_1,s_2$ whose $x$-coordinate is different from $a$ must be compatible for $\dep(y,z)$. To deal with the extra constraint on the $z$-blocks, one should rephrase a bit the criterion: one has to look at pairs of assignments $s_1,s_2$ such that their $x$-coordinate is different from $a$ or when it is equal to $a$, $s_1$ (similarly for $s_2$) has a corresponding assignment $s$ with $s(x)\neq a$ and $s(z)=s_1(z)$ i.e. a $s$ that would not be part of the constant block on $x$ but which also breaks the $z$-block condition with either $s_1$ or $s_2$. 

Let $C(s,a,X)$ be the following formula:
\[
s(x)\neq a \vee \exists s'\in X \ (s'(x)\neq a \wedge s(z)=s'(z))
\]

Let $\varphi(s)$ be the following first order formula:

\[ (\forall s_1\ C(s_1,s(x),X))(\forall s_2\ C(s_2,s(x),X)) \ s_1(y)=s_2(y) \rightarrow s_1(z)=s_2(z)
\]

We claim that it is equivalent for a team $X$ that:
\begin{enumerate}
    \item $X\models \dep(x) \vee^b_z \dep(y,z)$
    \item Either $X\models \dep(y,z)$ or  $\exists s \ X(s) \wedge \varphi(s)$
\end{enumerate}

Suppose $X\models \dep(x) \vee^b_z \dep(y,z)$. Then, there exists a partition of $X$ into $Y,Z$ such that $Y\models \dep(x)$ and $Z\models \dep(y,z)$ such that $Y,Z$ are $z$-blocks. Without loss of generality, suppose $Y$ is not empty (if not then  $X\models \dep(y,z)$). Let $a$ be the constant value of $x$ in $Y$ and let $s_0\in Y$ such that $s_0(x)=a$. 
Again without loss of generality, we may assume that $Y$ and $Z$ are disjoint or, equivalently, that  $Z=X\setminus Y$. 
This is so because if a tuple $(a,b,c)$ is in $Y\cap Z$, then, since  $Z$ is a  $z$-block, then every tuple of the  $(a,b',c)$ in $Y$
must also be in $Z$, hence we can remove from $Y$ all tuples of the form $(a,b',c)$.
 Now, since   $Z$ is a $z$-block and $Z=X\backslash Y$, we have that each assignment  $s\in Z$ satisfies also the formula $C(s,a,X)$: $Z$ contains all $s$ such that $s(x)\neq a$ (because $Z=X\backslash Y$),   but it also contains all $s$ with $s(x)=a$ for which there is a $s'$ with $s'(x)\neq a$ and $s(z)=s'(z)$ (because $Z$ is a  $z$-block). Hence $\varphi(s_0)$ is true.

Conversely suppose that $\exists s \ X(s) \wedge \varphi(s)$ holds (if $X\models \dep(y,z)$, then the implication is trivial). Let $s_0\in X$ such that $\varphi(s_0)$ is true and let $a=s_0(x)$. Let $Z=\{s: C(s,a,X)\}$. 
%By definition $Z$ is a $z$-block: every $s\in Z$ drag into $Z$ all other assignments $s'$ with $s(z)=s'(z)$.
%{\color{red}I think that the claim that $Z$ is a $z$-block needs some explanation. Here it is.}
We claim that $Z$ is a $z$-block. Assume that $s\in Z$ and $s^*\in X$ is such that $s(z)=s^*(z)$. We have to show that $s^*$ satisfies $C(s^*,a,X)$. If $s^*(x)\not = a$, then $C(s^*,a,X)$ holds. Suppose then that $s^*(x)=a$. If $s(x)\not = a$, then $s^*$ satisfies $\exists s'\in X \ (s'(x)\neq a \wedge s(z)=s'(z))$ by taking $s'$to be $s$. If $s(x)=a$, then there is some $s'$ such that
$\exists s'\in X \ (s'(x)\neq a \wedge s(z)=s'(z))$. Since $s(z)=s^*(z)$, we can use $s'$ to witness that $C(s^*,a,X)$ holds.
Since $\varphi(s_0)$ is true, we have that $Z\models \dep(y,z)$. Let $Y=X\backslash Z$. Every $s\in Y$ is such that $s(x)=a$, so $Y\models \dep(x)$. Since $Z$ is a $z$-block and $Y=X\backslash Z$, we have that $Y$ is obviously a $z$-block too.  
\end{proof}

We now consider the last remaining case.

\begin{lemma} \label{lem-constancy-3}
$\MC(\dep(x) \vee^b_z \dep(x,z))$ is in $\FO$.
\end{lemma}
\begin{proof}
 First, note that
there are teams $X$ such that
$X \models \dep(x) \vee \dep(x,z)$, but $X\not \models \dep(x) \vee^b_y \dep(x,z)$. Concretely,
let $X^*$ be the team

\[
 \begin{array}{|c|c|}\hline
   x & z \\ \hline
   a & b_1  \\ \hline
   a & b_2  \\ \hline
   a_1 & b_1 \\ \hline
  a_2 & b_2 \\ \hline
 \end{array}
 \]
 where $b_1\not = b_2$, $a_1\not = a$,  $a_2\not = a$, $a_1 \not = a_2$.
 Then  $X^* \models  \dep(x) \vee \dep(x,z)$, via the split $Y=\{(a,b_1), (a,b_2)\}$ and $Z=\{(a_1,b_1), (a_2,b_2)\}$. However, it holds that $X\not \models  \dep(x) \vee^b_z \dep(x,z)$, since every split of $X^*$ either violates the $y$-block constraint (as the preceding split does) or it violates $\dep(x,z)$ (as the split
 $Y=\{(a_1,b_1)\}$ and $Z = \{(a,b_1),(a,b_2),(a_2,b_2)\}$ does).
 Thus, the state of affairs here is different from that in Lemma \ref{lem:x-block-constancy}.

 We now claim that the following statements are equivalent for a team $X$ with domain $\{x,z\}$:
 \begin{enumerate}
 \item $X\models \dep(x) \vee^b_z \dep(x,z)$;
 \item $X\models \dep(x) \vee\dep(x,z)$
and no team isomorphic to $X^*$ is a subteam of $X$.
\end{enumerate}
To prove the above claim, assume first that
$X\models \dep(x) \vee^b_z \dep(x,z)$. Then, $X\models \dep(x) \vee \dep(x,z)$; furthermore, no team isomorphic to $X^*$ can be a subteam of $X$, since, as argued earlier, $X^*\not \models \dep(x) \vee^b_z \dep(x,z)$. For the other direction, assume that $X\models \dep(x) \vee\dep(x,z)$
and no team isomorphic to $X^*$ is  a subteam of $X$. Since $X\models \dep(x)\vee \dep(x,z)$, there are two subteams $Y$ and $Z$ of $X$ such that
$X=Y\cup Z$, $Y\models \dep(x)$, and $Z\models \dep(x,z)$. Since $Y\models \dep(x)$, there is a value $a$ such that $s(x)=a$, for every $s\in Y$. Let $b_1$ be a value such that the assignment $(a,b_1)$ is in $ Y$. We distinguish the following cases:
\begin{enumerate}
\item 
If $(a,b_1)$ is also in $Z$, then remove $(a,b_1)$ from $Y$, but keep it in $Z$. 
\item If $(a,b_1)$ is not in $Z$ and if there is no assignment in $Z$ of the form $(a_1,b_1)$
with $a_1\not = a$, then keep $(a,b_1)$ in $Y$.
\item If $(a,b_1)$ is not in $Z$ and if there is an assignment in $Z$ of the form $(a_1,b_1)$ with $a_1\not = a$, then move
$(a,b_1)$ to $Z$.  If $Z$ contains an assignment of the form $(a,b_2)$ with $b_1\not = b_2$, then move $(a,b_2)$ to $Y$.
\end{enumerate}
Let $Y'$ and $Z'$ be the subteams of $X$  obtained from $Y$ and $Z$ this way. Since no subteam of $X$ is isomorphic to $X^*$, it follows that $Z'$ does not contain an assignment of the form $(a_2,b_2)$ with $a\not = a_2$, $a_1\not = a_2$,  $b_1\not = b_2$; hence, we have that $Z'\models \dep(x,y)$. Thus,
$X\models \dep(x) \vee^b_z \dep(x,z)$ via the split  $Y'$ and $Z'$.

Since each of the conditions ``$X\models \dep(x) \vee \dep(x,z)$'' and ``no subteam isomorphic to $X^*$ is a subteam of $X$'' is in $\FO$, it follows that the model-checking problem for $\dep(x) \vee^b_z \dep(x,z)$ is in $\FO$.
\end{proof}

%%%%%%%%%%%%%%%%%%%%%%%%%%%%%%
%%%%%% Useless below unless we want to consider general case for larger domain 
% It is a also known (see~\cite{JaKontinen13}) that the model checking of   $\dep(x,y)\vee \dep(u,v)$ is $\nl$-complete. The completeness proof extends to  $\dep(x,y)\vee_t^b \dep(u,v)$ for distinct $x,y,t,u,v$.

% \begin{lemma}
%     Let $x,y,t,u,v$ be all distinct variables, then the model-checking of $\dep(x,y)\vee_t^b \dep(u,v)$ is $\nl$-complete
% \end{lemma}

% \begin{proof} Only the hardness proof needs to be discussed.
%     Let $\varphi$ be a propositional formula in $2$-CNF. Let $X$ with $\dom(X)=\{x,y,u,v\}$ be the team built in ~\cite{JaKontinen13} such that: $\varphi$ is satisfiable iff $X\models \dep(x,y)\vee \dep(u,v)$. Let's fix an enumeration $s_1,...,s_n$ of the assignments in $X$. Let us denote by $s_i^t$ the assignment defined by: $s_i^t(var)=s_i(var)$ for $var\in\{x,y,u,v\}$  and $s_i^t(t)=i$. Let $X'=\{s_i^t: s_i\in X\}$. Since all values of $t$ in the assignments are pairwise distinct, the expressive power of the block disjunction on $t$ is annihilated and  then

%     \[X\models \dep(x,y)\vee \dep(u,v) \iff X'\models \dep(x,y)\vee_t^b \dep(u,v).\]
% \end{proof}

%%%%%%%%%% FO
\section{The case of constancy atoms (ter)}

We now turn attention to disjunctions of two unary dependence atoms in which at least one of these two atoms is a constancy atom. There are four such disjunctions:
\begin{enumerate}
    \item $\dep(x) \vee \dep(y)$
    \item $\dep(y) \vee \dep(x,y)$
    \item $\dep(x) \vee \dep(x,y)$ 
    \item $\dep(x) \vee \dep(y,z)$. 
\end{enumerate}
As shown in \cite{FKM-CSL-2026}, the model-checking problem for each of these formulas is in $\FO$. We now consider the model-checking problem for block disjunctions arising from these formulas. We begin with a useful lemma.

\begin{lemma} \label{lem:constancy}
Consider a  block disjunction 
of the form $\dep(x)\vee \dep(u,v)$, where
$u,v$ may be equal to $x$ or to each other (thus,  $\dep(u,v)$ could be a constancy atom). Then 
$\MC(\dep(x)\vee \dep(u,v))$ is 
equivalent to $\MC(\dep(x)\vee^b_x \dep(u,v))$.
Consequently, $\MC(\dep(x)\vee^b_x \dep(u,v))$  is in $\FO$.
%and, in fact, it is 
%definable by a universal $\FO$-formula.
\end{lemma}
\begin{proof}
Let $X$ be a team with domain $\{x,u,v\}$. We will show that the following statements are equivalent:
\begin{enumerate}
    \item[(1)] $X\models \dep(x)\vee \dep(u,v)$;
    \item[(2)] $X\models \dep(x)\vee^b_x \dep(u,v)$.
\end{enumerate}
The direction $(2) \Longrightarrow (1)$ is obvious, so we focus on the direction $(1) \Longrightarrow (2)$. Assume that $X\models \dep(x) \vee \dep(u,v)$. Then there are two subteams $Y$ and $Z$ of $X$ such that $X=Y\cup Z$, $Y\models \dep(x)$ and $Z\models \dep(u,v)$. Since $Y\models \dep(x)$, we have that there is a constant value $a$ such that all the entries in the $x$-column of $Y$ are equal to $a$. 
If $x\not = u$ and $x\not = v$, then the subteams $Y$ and $Z$ witness also the fact
that $X\models \dep(x)\vee^b_x \dep(u,v)$. 
So, assume that $x=u$ (the case in which  $x=v$ is similar).  If $Z$ contains  assignments $s$ such that $s(x)=a$, then move all such assignments to $Y$. Let $Y'$ and $Z'$ be the resulting teams. Then $Y'$ is a $x$-block, $Y'\models \dep(x)$, and $Z'\models \dep(u,v)$ by downward closure. Thus, $Y'$ and $Z'$ witness the fact that $X\models \dep(x)\vee^b_x \dep(u,v)$. \qed
\end{proof}

\begin{proposition}\label{prop:FO-constancy-1}
The model-checking problem for the following block disjunctions is in $\FO$:
\begin{enumerate}
\item  $\dep(x) \vee^b_x \dep(y)$
\item $\dep(y) \vee^b_x \dep(x,y)$
\item $\dep(y) \vee^b_y \dep(x,y)$
\item  $\dep(x) \vee^b_x \dep(x,y)$
\item  $\dep(x) \vee^b_y \dep(x,y)$
\item  $\dep(x) \vee^b_x \dep(y,z)$
\item  $\dep(x) \vee^b_y \dep(y,z)$.
\end{enumerate}
\end{proposition}
\begin{proof}
With the exception of the  block disjunction 
$\dep(x) \vee^b_y \dep(x,y)$ (item 5.), the result follows immediately from Lemma \ref{lem:FO-suff} or from Lemma \ref{lem:constancy}.  So, we focus on 
$\dep(x) \vee^b_y \dep(x,y)$. First, note that
there are teams $X$ such that
$X \models \dep(x) \vee \dep(x,y)$, but $X\not \models \dep(x) \vee^b_y \dep(x,y)$. Concretely,
let $X^*$ be the team

\[
 \begin{array}{|c|c|}\hline
   x & y \\ \hline
   a & b_1  \\ \hline
   a & b_2  \\ \hline
   a_1 & b_1 \\ \hline
  a_2 & b_2 \\ \hline
 \end{array}
 \]
 where $b_1\not = b_2$, $a_1\not = a$,  $a_2\not = a$, $a_1 \not = a_2$.
 Then  $X^* \models  \dep(x) \vee \dep(x,y)$, via the split $Y=\{(a,b_1), (a,b_2)\}$ and $Z=\{(a_1,b_1), (a_2,b_2)\}$. However, it holds that $X\not \models  \dep(x) \vee^b_y \dep(x,y)$, since every split of $X^*$ either violates the $y$-block constraint (as the preceding split does) or it violates $\dep(x,y)$ (as the split
 $Y=\{(a_1,b_1)\}$ and $Z = \{(a,b_1),(a,b_2),(a_2,b_2)\}$ does).

 We now claim that the following statements are equivalent for a team $X$ with domain $\{x,y\}$:
 \begin{enumerate}
 \item $X\models \dep(x) \vee^b_y \dep(x,y)$;
 \item $X\models \dep(x) \vee\dep(x,y)$
and no team isomorphic to $X^*$ is a subteam of $X$.
\end{enumerate}
To prove the above claim, assume first that
$X\models \dep(x) \vee^b_y \dep(x,y)$. Then, $X\models \dep(x) \vee \dep(x,y)$; furthermore, no team isomorphic to $X^*$ can be a subteam of $X$, since, as argued earlier, $X^*\not \models \dep(x) \vee^b_y \dep(x,y)$. For the other direction, assume that $X\models \dep(x) \vee\dep(x,y)$
and no team isomorphic to $X^*$ is  a subteam of $X$. Since $X\models \dep(x)\vee \dep(x,y)$, there are two subteams $Y$ and $Z$ of $X$ such that
$X=Y\cup Z$, $Y\models \dep(x)$, and $Z\models \dep(x,y)$. Since $Y\models \dep(x)$, there is a value $a$ such that $s(x)=a$, for every $s\in Y$. Let $b_1$ be a value such that the assignment $(a,b_1)$ is in $ Y$. We distinguish the following cases:
\begin{enumerate}
\item 
If $(a,b_1)$ is also in $Z$, then remove $(a,b_1)$ from $Y$, but keep it in $Z$. 
\item If $(a,b_1)$ is not in $Z$ and if there is no assignment in $Z$ of the form $(a_1,b_1)$
with $a_1\not = a$, then keep $(a,b_1)$ in $Y$.
\item If $(a,b_1)$ is not in $Z$ and if there is an assignment in $Z$ of the form $(a_1,b_1)$ with $a_1\not = a$, then move
$(a,b_1)$ to $Z$.  If $Z$ contains an assignment of the form $(a,b_2)$ with $b_1\not = b_2$, then move $(a,b_2)$ to $Y$.
\end{enumerate}
Let $Y'$ and $Z'$ be the subteams of $X$  obtained from $Y$ and $Z$ this way. Since no subteam of $X$ is isomorphic to $X^*$, it follows that $Z'$ does not contain an assignment of the form $(a_2,b_2)$ with $a\not = a_2$, $a_1\not = a_2$,  $b_1\not = b_2$; hence, we have that $Z'\models \dep(x,y)$. Thus,
$X\models \dep(x) \vee^b_y \dep(x,y)$ via the split  $Y'$ and $Z'$.

Since each of the conditions ``$X\models \dep(x) \vee \dep(x,y)$'' and ``no subteam isomorphic to $X^*$ is a subteam of $X$'' is in $\FO$, it follows that the model-checking problem for $\dep(x) \vee^b_y \dep(x,y)$ is in $\FO$.
\end{proof}

\begin{proposition}\label{prop:FO-constancy-2}
The model-checking problem for the following block disjunction is in $\FO$: $\dep(x) \vee^b_z \dep(y,z)$.
\end{proposition}

\begin{proof}
If a team $X$ satisfies  $\dep(x) \vee^b_z \dep(y,z)$ then it must also satisfy $\dep(x) \vee \dep(y,z)$. For this, it is equivalent to state that there exists a value $a\in A$ such that every pairs of assignments $s_1,s_2$ whose $x$-coordinate is different from $a$ must be compatible for $\dep(y,z)$. To deal with the extra constraint on the $z$-blocks, one should rephrase a bit the criterion: one has to look at pairs of assignments $s_1,s_2$ such that their $x$-coordinate is different from $a$ or when it is equal to $a$, $s_1$ (similarly for $s_2$) has a corresponding assignment $s$ with $s(x)\neq a$ and $s(z)=s_1(z)$ i.e. a $s$ that would not be part of the constant block on $x$ but which also breaks the $z$-block condition with either $s_1$ or $s_2$. 

Let $C(s,a,X)$ be the following formula:
\[
s(x)\neq a \vee \exists s'\in X \ (s'(x)\neq a \wedge s(z)=s'(z))
\]

Let $\varphi(s)$ be the following first order formula:

\[ (\forall s_1\ C(s_1,s(x),X))(\forall s_2\ C(s_2,s(x),X)) \ s_1(y)=s_2(y) \rightarrow s_1(z)=s_2(z)
\]

We claim that it is equivalent for a team $X$ that:
\begin{enumerate}
    \item $X\models \dep(x) \vee^b_z \dep(y,z)$
    \item Either $X\models \dep(y,z)$ or  $\exists s \ X(s) \wedge \varphi(s)$
\end{enumerate}

Suppose $X\models \dep(x) \vee^b_z \dep(y,z)$. Then, there exists a partition of $X$ into $Y,Z$ such that $Y\models \dep(x)$ and $Z\models \dep(y,z)$ such that $Y,Z$ are $z$-blocks. Without loss of generality, suppose $Y$ is not empty (if not then  $X\models \dep(y,z)$). Let $a$ be the constant value of $x$ in $Y$ and let $s_0\in Y$ such that $s_0(x)=a$. 
Again without loss of generality, we may assume that $Y$ and $Z$ are disjoint or, equivalently, that  $Z=X\setminus Y$. 
This is so because if a tuple $(a,b,c)$ is in $Y\cap Z$, then, since  $Z$ is a  $z$-block, then every tuple of the  $(a,b',c)$ in $Y$
must also be in $Z$, hence we can remove from $Y$ all tuples of the form $(a,b',c)$.
 Now, since   $Z$ is a $z$-block and $Z=X\backslash Y$, we have that each assignment  $s\in Z$ satisfies also the formula $C(s,a,X)$: $Z$ contains all $s$ such that $s(x)\neq a$ (because $Z=X\backslash Y$),   but it also contains all $s$ with $s(x)=a$ for which there is a $s'$ with $s'(x)\neq a$ and $s(z)=s'(z)$ (because $Z$ is a  $z$-block). Hence $\varphi(s_0)$ is true.

Conversely suppose that $\exists s \ X(s) \wedge \varphi(s)$ holds (if $X\models \dep(y,z)$, then the implication is trivial). Let $s_0\in X$ such that $\varphi(s_0)$ is true and let $a=s_0(x)$. Let $Z=\{s: C(s,a,X)\}$. 
%By definition $Z$ is a $z$-block: every $s\in Z$ drag into $Z$ all other assignments $s'$ with $s(z)=s'(z)$.
%{\color{red}I think that the claim that $Z$ is a $z$-block needs some explanation. Here it is.}
We claim that $Z$ is a $z$-block. Assume that $s\in Z$ and $s^*\in X$ is such that $s(z)=s^*(z)$. We have to show that $s^*$ satisfies $C(s^*,a,X)$. If $s^*(x)\not = a$, then $C(s^*,a,X)$ holds. Suppose then that $s^*(x)=a$. If $s(x)\not = a$, then $s^*$ satisfies $\exists s'\in X \ (s'(x)\neq a \wedge s(z)=s'(z))$ by taking $s'$to be $s$. If $s(x)=a$, then there is some $s'$ such that
$\exists s'\in X \ (s'(x)\neq a \wedge s(z)=s'(z))$. Since $s(z)=s^*(z)$, we can use $s'$ to witness that $C(s^*,a,X)$ holds.
Since $\varphi(s_0)$ is true, we have that $Z\models \dep(y,z)$. Let $Y=X\backslash Z$. Every $s\in Y$ is such that $s(x)=a$, so $Y\models \dep(x)$. Since $Z$ is a $z$-block and $Y=X\backslash Z$, we have that $Y$ is obviously a $z$-block too.  
\end{proof}

%%%%%
%%%%% Statement of main theorem again
%%%%%
% We are now ready to state a dichotomy result for the complexity of the block disjunction of two unary dependence atoms.

% \begin{theorem}\label{thm:disj-block-dich}
%     Let $\varphi$ be a block disjunction of two unary dependence atoms.
% \begin{itemize}
% \item If $\varphi$ is (up-to-symmetry) one of  $\dep(x,y)\vee^b_v  \dep(u,v)$, $\dep(x,z)\vee^b_z \dep(y,z)$, $\dep(x,y)\vee^b_z \dep(y,z)$, $\dep(x,y)\vee^b_y \dep(x,z)$, then $\MC(\varphi)$
% is $\NLOGSPACE$-complete.
% \item If $\varphi=\dep(x,y)\vee_y^b \dep(x,y)$, then $\MC(\varphi)$ is  $\LOGSPACE$-complete.
% \item In all other cases, $\MC(\varphi)$ is in $\FO$.
% In fact, $\MC(\varphi)$ is definable by a universal $\FO$-formula.
% \end{itemize}
% \end{theorem}

} % end of comment of old part on constancy atoms

\bibliographystyle{abbrv}
\bibliography{bib,biblio,references}

\end{document}